%% file: main.tex
\PassOptionsToPackage{dvipsnames}{xcolor}
\documentclass[aps,prl,reprint,groupedaddress,10pt,nofootinbib,amsmath,amssymb,floatfix,nobalancelastpage]{revtex4-2}
\usepackage[T1]{fontenc}
\usepackage{lmodern}
\usepackage{booktabs,graphicx,bm,array}
\usepackage[compat=1.1.0]{tikz-feynman}
\tikzfeynmanset{warn luatex=false}
\usetikzlibrary{arrows.meta,decorations.markings,decorations.pathmorphing}
\newsavebox{\cutsbox}
\DeclareRobustCommand{\EM}[1]{\hyperlink{em:#1}{[EM-#1]}}
\newcommand{\emhead}[2]{\par\setcounter{equation}{0}%
 \renewcommand{\theequation}{#1\arabic{equation}}\renewcommand{\theHequation}{EM#1.\arabic{equation}}%
 \hypertarget{em:#1}{}\noindent\textit{#1. #2}---\ignorespaces}
\definecolor{citationteal}{RGB}{0,105,92}
\usepackage[colorlinks=true,linkcolor=MidnightBlue,citecolor=citationteal,urlcolor=MidnightBlue]{hyperref}
\newcommand{\as}{a_s}
\newcommand{\eps}{\epsilon}
\newcommand{\dd}{\mathrm{d}}
\newcommand{\MS}{\overline{\mathrm{MS}}}
\newcommand{\fr}[1]{\mkern1.5mu\underline{#1\vphantom{q_j}}\mkern1.5mu}
\begin{document}
\setcounter{secnumdepth}{3}
\title{Semi-Inclusive Deep-Inelastic Scattering at Third Order in QCD}
\author{Taushif Ahmed}
\email{taushif.ahmed@ur.de}
\author{Syed Mehedi Hasan}
\email{syed-mehedi.hasan@ur.de}
\affiliation{Institute for Theoretical Physics, University of Regensburg, 93040 Regensburg, Germany}
\begin{abstract}
We present the third-order QCD coefficient functions of unpolarized semi-inclusive deep-inelastic scattering for all partonic channels, with every two-variable real-emission master integral solved analytically. Beyond polylogarithms, the integrals involve elliptic and K3-type kernels. We find that a K3-associated non-polylogarithmic contribution survives in the finite coefficient functions after mass factorization. At the Electron-Ion Collider the corrections change the second-order pion cross section by $-0.75\%$ to $+8.20\%$ and reduce its scale dependence up to sixfold. They supply the hard-scattering input for precision fragmentation fits.
\end{abstract}
\maketitle

\section{Introduction}
Identifying a hadron in deep-inelastic lepton--nucleon scattering provides access to the flavour structure of the nucleon and to the mechanism by which quarks and gluons fragment into hadrons. In semi-inclusive deep-inelastic scattering (SIDIS), the charge and species of the detected hadron weight the quark and antiquark distributions with different fragmentation functions (FFs). The resulting flavour sensitivity complements inclusive deep-inelastic scattering (DIS) and single-hadron production in $e^+e^-$ annihilation~\cite{FieldFeynman:1978,Aschenauer:2019kzf}. Measurements by HERMES and COMPASS~\cite{HERMES:2012uyd,COMPASS:2016xvm,COMPASS:2024gje,COMPASS:2025bfn} and the much wider kinematic reach of the Electron-Ion Collider (EIC)~\cite{AbdulKhalek:2021gbh} motivate a common high-precision description of parton distribution functions (PDFs) and FFs.

Following the next-to-leading order (NLO) calculations~\cite{Altarelli:1979kv,Baier:1979sp,deFlorian:1997zj}, threshold approximations provided the first estimates of the next-to-next-to-leading order (NNLO) corrections~\cite{Abele:2021nyo} and enabled their inclusion in fragmentation fits~\cite{Borsa:2022ff,AbdulKhalek:2022laj}. Two independent calculations established exact NNLO results: the leading-colour quark non-singlet contribution~\cite{Goyal:2023zdi} and the complete unpolarized coefficients~\cite{Bonino:2024qbh}. The complete unpolarized and polarized NNLO coefficient functions~\cite{Goyal:2024emo,Goyal:2024pol,Bonino:2024wgg} and a single-valued representation of these results~\cite{HaugWunder:SIDIS} provide a basis for precision fragmentation analyses~\cite{Gao:2025hlm,Soleymaninia:2026edd}. Recent work extends NNLO QCD to neutral- and charged-current SIDIS~\cite{Bonino:2025EW,Bonino:2025polEW,Goyal:2026EW}, with applications to neutrino-induced hadron production~\cite{Bonino:2025nu}, and QED and mixed QCD--QED corrections are known through second order~\cite{Goyal:2025QED}.

At large partonic momentum fractions the restricted phase space enhances logarithms of the distance from threshold. Resummation gives approximate third-order corrections and, more recently, soft and virtual terms through fourth order~\cite{Anderle:2013resum,Abele:2022wuy,Goyal:2025bzf}. However, a large measured momentum fraction in one variable need not imply proximity to the double partonic threshold. The complete two-variable coefficient functions are therefore needed to determine the accuracy of these approximations and to disentangle corrections in different flavour channels. The first unpolarized N$^3$LO SIDIS cross sections were obtained using two-dimensional transverse-momentum subtraction~\cite{Dong:2026uvw}, a method subsequently applied to polarized scattering~\cite{Dong:2026pol}.

Here we compute the complete unpolarized, massless photon-exchange coefficient functions through N$^3$LO by a direct calculation of all real and virtual contributions, obtaining analytic representations of the required real-emission master integrals as functions of both partonic momentum fractions. The main new features are as follows. Each triple-real master integral has a definite power behaviour in both fractions at the double threshold, which constrains the boundary conditions of its differential equations. All real-emission master integrals that enter the finite coefficients are expressed through generalized polylogarithms or iterated integrals with algebraic, elliptic and K3-type kernels, which we call Frobenius integrals, constructed sector by sector without a global canonical basis. A K3-associated period sector survives in the finite, mass-factorized coefficients of both structure functions in all seven partonic channels after the electric-charge sums in five-flavour QCD. The endpoint distributions are separated in closed form. The coefficient functions are provided in terms of generalized polylogarithms and Frobenius integrals~\cite{AhmedHasan:zenodo}. The latter are evaluated numerically from local series expansions, so that the result, resolved by channel and free of a slicing parameter, can be computed at any interior point of the partonic phase space.

\begin{table}[t]
\caption{Partonic channels $a\to b$ at third order. Second column: final states of $\gamma^*a$, with the fragmenting parton $b$ underlined and $j\ne i$; a final state appears once for each parton that can fragment. Final states with four, three, two and one partons are the triple-real (RRR), double-real--virtual (RRV), real--double-virtual (RVV) and triple-virtual (VVV) contributions; semicolons separate them. Last column: electric-charge factors, with $S_1=\sum_f e_f$ and $S_2=\sum_f e_f^2$. $^{\dagger}$Loop-induced square of one-loop amplitudes.}
\label{tab:charges}
\renewcommand{\arraystretch}{1.25}
\begin{ruledtabular}
\begin{tabular}{lll}
$a\to b$ & Final states of $\gamma^*a$ & Charge factors\\
\hline
$q_i\to q_i$ & $\fr{q_i}ggg,\ \fr{q_i}q_j\bar q_jg,\ \fr{q_i}q_i\bar q_ig;$ & $e_i^2,\ S_2,\ e_iS_1$\\
 & $\fr{q_i}gg,\ \fr{q_i}q_j\bar q_j,\ \fr{q_i}q_i\bar q_i;\ \ \fr{q_i}g;\ \ \fr{q_i}$ & \\
$q_i\to\bar q_i$ & $q_iq_i\fr{\bar q_i}g;\ \ q_iq_i\fr{\bar q_i}$ & $e_i^2$\\
$q_i\to q_j$ & $q_i\fr{q_j}\bar q_jg;\ \ q_i\fr{q_j}\bar q_j$ & $e_i^2,\ e_j^2,\ e_ie_j$\\
$q_i\to\bar q_j$ & $q_iq_j\fr{\bar q_j}g;\ \ q_iq_j\fr{\bar q_j}$ & $e_i^2,\ e_j^2,\ e_ie_j$\\
$q_i\to g$ & $q_igg\fr{g},\ q_iq_j\bar q_j\fr{g},\ q_iq_i\bar q_i\fr{g};$ & $e_i^2,\ S_2,\ e_iS_1$\\
 & $q_ig\fr{g};\ \ q_i\fr{g}$ & \\
$g\to q_i$ & $\fr{q_i}\bar q_igg,\ \fr{q_i}\bar q_iq_j\bar q_j,\ \fr{q_i}\bar q_iq_i\bar q_i;$ & $e_i^2,\ S_2,\ e_iS_1$\\
 & $\fr{q_i}\bar q_ig;\ \ \fr{q_i}\bar q_i$ & \\
$g\to g$ & $q_i\bar q_ig\fr{g};\ \ q_i\bar q_i\fr{g};\ \ \fr{g}g^{\dagger}$ & $S_2,\ S_1^2$\\
\end{tabular}
\end{ruledtabular}
\end{table}

\section{Theoretical framework}
For $\ell(k)+N(P)\to\ell(k')+h(P_h)+X$, with $q=k-k'$ and $Q^2=-q^2$, we use
\begin{equation}
 \begin{gathered}
 \begin{tikzpicture}[x=1.45cm,y=1.75cm,font=\footnotesize,
   line cap=round,line join=round,every node/.style={inner sep=1.5pt},
   flow/.style={postaction={decorate},decoration={markings,
     mark=at position .57 with {\arrow{Stealth[length=3.1pt,width=3pt]}}}},
   lepton/.style={flow,line width=.75pt},
   hadron/.style={flow,line width=.9pt,draw=blue!45!black}]
   \coordinate (L) at (-.44,.52);
   \coordinate (H) at (.25,-.28);
   \draw[lepton] (-1.68,.52) -- (L) node[pos=.33,above] {$\ell(k)$};
   \draw[lepton] (L) -- (.78,1.04) node[pos=.7,above] {$\ell(k')$};
   \draw[decorate,decoration={snake,amplitude=1.15pt,segment length=4.2pt},
     line width=.55pt] (L) -- (H);
   \path (L) -- (H) node[midway,right=3pt] {$\gamma^*(q)$};
   \fill (L) circle (1.2pt);
   \draw[hadron] (-1.68,-.28) -- (H) node[pos=.27,above] {$N(P)$};
   \draw[hadron] (H) -- (1.64,.15) node[pos=.74,above] {$h(P_h)$};
   \foreach \y in {-.57,-.72,-.87}
     \draw[black!60,line width=.42pt] (H) -- (1.44,\y);
   \node[right] at (1.46,-.72) {$X$};
   \filldraw[fill=blue!12,draw=blue!45!black,line width=.65pt]
     (H) ellipse [x radius=5.8pt,y radius=4.5pt];
 \end{tikzpicture}
 \end{gathered}
 \quad
 \begin{aligned}
 x&=\frac{Q^2}{2P\cdot q},\\
 y&=\frac{P\cdot q}{P\cdot k},\\
 z&=\frac{P\cdot P_h}{P\cdot q}.
 \end{aligned}
\end{equation}
After integration over the transverse momentum and azimuth of the hadron, the photon-exchange cross section is
\begin{equation}
 \frac{\dd^3\sigma^h}{\dd x\,\dd y\,\dd z}
 =\frac{4\pi\alpha^2}{Q^2}\left[
 \frac{1+(1-y)^2}{2y}G_1+\frac{1-y}{y}(G_2-G_1)\right],
 \label{eq:xsec}
\end{equation}
where $G_1=2F_1$, $G_2=F_2/x$, $Q^2=xys$, $s=(P+k)^2$, and $\alpha$ is the fine-structure constant. Collinear factorization gives
\begin{align}
 &G_i=\sum_{a,b}f_a(\mu_F)\otimes_{x'}C_{i,ab}\otimes_{z'}D_b^h(\mu_D),
 \label{eq:factorization}\\
 &C_{i,ab}=\sum_{n=0}^3\as^n(\mu_R)\,C_{i,ab}^{(n)}(x',z';\ell_R,\ell_F,\ell_D)+O(\as^4),
 \label{eq:expansion}
\end{align}
with $a$ the incoming and $b$ the fragmenting parton, $\as=\alpha_s/(4\pi)$ and $\ell_X=\ln(\mu_X^2/Q^2)$ for the renormalization, factorization and fragmentation scales $\mu_R$, $\mu_F$ and $\mu_D$. Coupling, PDFs and FFs are defined in the $\MS$ scheme. In the convolutions, $\int_x^1\dd\xi/\xi\int_z^1\dd\zeta/\zeta$, the partons have momenta $p_1=\xi P$ and $p_2=P_h/\zeta$, and $x'=x/\xi$, $z'=z/\zeta$. At Born level $C^{(0)}_{i,qq}=e_q^2\delta(1-x')\delta(1-z')$; the longitudinal combination $F_L=x(G_2-G_1)$ starts at NLO. Up to charge conjugation and flavour relabelling there are seven channels; Table~\ref{tab:charges} lists the contributing processes and the electric-charge factors, and Table~\ref{tab:colour} in the End Matter the colour factors. The charge factors record where the photon couples in the amplitude and its conjugate: to the incoming quark ($e_i^2$), to a second quark line of observed flavour ($e_j^2$, $e_ie_j$) or of unobserved flavour, summed ($S_2$, $e_iS_1$), or to a closed quark loop ($e_iS_1$, $S_1^2$). Summing the entries of Table~\ref{tab:charges} gives 18 coefficients for each of $F_1$ and $F_L$.

\section{Calculation}
We extend the direct partonic calculation used at NNLO~\cite{Goyal:2023zdi,Bonino:2024qbh,Goyal:2024emo}. The contributions (Fig.~\ref{fig:cuts}) comprise RRR, RRV, RVV and VVV terms and the loop-induced square. Counting distinct fragmenting partons, the five classes comprise $13+9+3+1+1=27$ subprocesses (Table~\ref{tab:charges}). We generate the amplitudes with QGRAF~\cite{Nogueira:1991ex} and perform the algebra in FORM~\cite{Kuipers:2012rf,Ruijl:2017dtg}. The identified final-state parton $p_2$ is selected by $\delta(z'-p_1\cdot p_2/(p_1\cdot q))$. Reverse unitarity~\cite{Anastasiou:2002yz,Ahmed:2016qhu} treats the on-shell constraints and the fragmentation measurement as cut propagators. Integration-by-parts identities, implemented with Kira and FireFly~\cite{Chetyrkin:1981qh,Laporta:2000dsw,Maierhofer:2017gsa,Klappert:2020nbg,Klappert:2019emp}, reduce 266 RRR and 163 RRV families with exact dependence on $x',z'$ and $d=4-2\eps$. The finite coefficient functions involve 1311 RRR and 772 RRV masters, compared with 20 and 7 at NNLO~\cite{Goyal:2024emo}, and 91 RVV masters, known in generalized polylogarithms (GPLs)~\cite{Goncharov:1998kja,Goncharov:2001iea} and required beyond their finite term~\cite{Garland:2002ak,Gehrmann:2023zpz}; the VVV contribution uses the known three-loop form factor~\cite{Baikov:2009bg,Gehrmann:2010tu}.

We solve the RRR and RRV masters with differential equations in both fractions~\cite{Gehrmann:1999as,Henn:2013pwa}. Ordering the masters by sectors makes the system block-triangular, and we solve it sector by sector. We bring each diagonal block to an $\eps$-factorized form in its own basis; for the elliptic and K3-type blocks the change of basis involves periods. The couplings to lower sectors are integrated order by order in $\eps$ by variation of constants~\cite{Laporta:2004rb,Argeri:2007up}. This recursive procedure yields a finite sum of iterated integrals. Those whose kernels involve periods or algebraic roots are the Frobenius integrals; we evaluate them to high precision through local Frobenius series and analytic continuation with our program FrobInt~\cite{FrobInt:program}. Maximal cuts identify twelve elliptic curves with distinct kinematics-dependent $j$-invariants, recurring in seventeen sector classes (twelve RRR and five RRV). Three additional blocks (two RRR and one RRV) are of K3 type: their maximal cuts are two-dimensional integrals on surfaces $w^2=P_6(\lambda_1,\lambda_2;x',z')$, with $P_6$ of degree six in the integration variables $\lambda_1,\lambda_2$; at the tested kinematics these surfaces resolve to K3 surfaces. Three further blocks involve cubic roots. Of the 2083 RRR and RRV masters, 1125 (661 RRR and 464 RRV) are GPLs and 958 are Frobenius integrals: in the chosen basis 167 have algebraic letters only, 632 depend on elliptic blocks and 159 on blocks of K3 type.

We use a second method, a radial--angular decomposition of the phase space in the rest frame of the unobserved partons, to check the solutions numerically at interior points. The angular part is expressed in terms of universal angular integrals~\cite{Somogyi:2011ir,Ahmed:2024pxr,Ahmed:2025yrx,Haug:2025sre,Ahmed:2026lam}, which admit GPL representations at every order in $\eps$~\cite{Ahmed:2026sxb}. The remaining radial integrations are over fixed domains~\cite{Ahmed:2024owh}.

The differential equations determine each master up to integration constants. We constrain them at the soft corner $x'=z'=1$, where several triple-real soft integrals are related to those for inclusive Higgs production~\cite{Anastasiou:2013srw} by a Beta-function factor~\cite{AhmedHasanRapakoulias:threshold}. At this singular point, the differential equations can admit local solutions with different powers of $u=1-x'$ and $v=1-z'$. The radial--angular analysis in the companion paper~\cite{AhmedHasanRapakoulias:threshold} proves that every physical RRR master near the double-soft corner has the form
\begin{equation}
 M_{\rm RRR}(u,v;\eps)=u^{A-3\eps}v^{B-3\eps}H(u,v;\eps),
 \label{eq:thresholdmaster}
\end{equation}
where the integers $A,B$ are fixed by the propagator powers and $H$ admits a convergent double Taylor expansion at each Laurent order in $\eps$. The allowed powers and analyticity of $H$ restrict the local solutions and hence their integration constants. Soft integrals and regularity supply further boundary conditions. Once fixed, the boundary conditions determine the differential-equation solution away from threshold. Singular factors such as $u^{-1-\eta\eps}$ are kept unexpanded in $\eps$ until their distributional expansion generates endpoint delta functions and plus distributions [Eq.~(\ref{eq:plus})]. For RRV masters we use the threshold powers $u^{a-k\eps}v^{b-l\eps}$ with integer $a,b$ and $k,l\in\{2,3\}$, supported by differential-equation and numerical checks. The proof of joint analyticity for RRR does not extend to RRV. For 1937 masters the corner conditions suffice without numerical interior input. For the other 146, at least one constant is taken from a numerical evaluation at $(x',z')=(8/13,2/7)$; their dependence on $x'$ and $z'$ remains analytic. Details of the master integrals and the calculation of the differential cross section will be presented in a separate publication~\cite{AhmedHasan:masters}.

\begin{figure*}[t]
\centering
\includegraphics[width=0.98\textwidth]{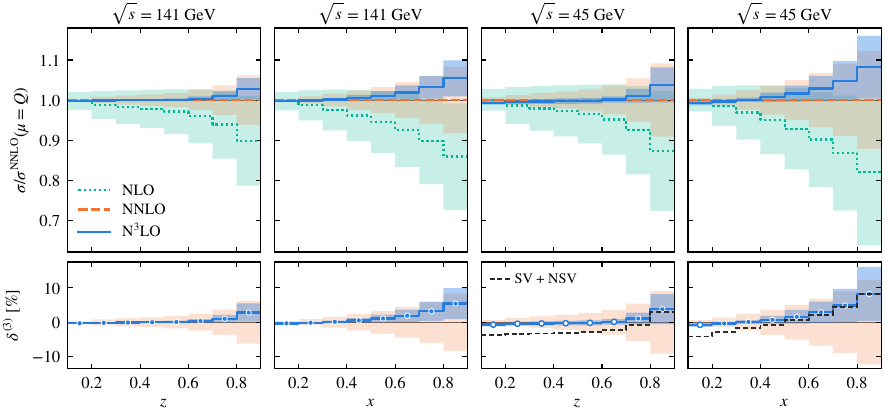}
\caption{Cross sections for $ep\to e\pi^+X$ at $y=0.3$ in bins of $z$ ($0.1<x<0.9$) and of $x$ ($0.1<z<0.9$), with CT18 NNLO PDFs and NPC23 NNLO FFs, normalized to NNLO at $\mu=Q$. Bands show the variation of the common scale by a factor of two. Lower panels: third-order correction $\delta^{(3)}$ with the N$^3$LO band, and the NNLO band about zero. The dark dashed steps at $45$~GeV give the soft-virtual plus next-to-soft (SV + NSV) approximation to $\delta^{(3)}$. Open circles mark bands set by scales below the bottom threshold.}
\label{fig:eic}
\end{figure*}

K3-type master integrals need not survive in the physical result: they can cancel in the sum over masters. For one triple-real block, we establish survival by analytically continuing the finite coefficient functions along closed paths in the complex $x'$ plane at fixed $z'$. After continuation to another sheet, a loop around a kinematic point where the K3 surface develops an additional singularity reveals the characteristic square-root behaviour of its period. The resulting monodromy test is independent of the master-integral basis and is nonzero for the finite, mass-factorized coefficients of both structure functions in all seven partonic channels after the physical charge sums for $n_f=5$. The argument uses exact soft-corner values, the differential equations and interval bounds~\EM{B}. The coefficient functions remain regular at this point on the physical branch. Further monodromy tests show that GPLs, even with algebraic letters, are insufficient to describe the surviving contribution. They also exclude a direct tensor product of two elliptic period systems; more general elliptic representations remain open. In a second triple-real block the analogous contribution cancels exactly upon including all coupled sectors. The coefficient functions thus require a broader class of functions than those appearing at NNLO.

As at NNLO~\cite{Goyal:2023zdi}, we separate terms with distributions in both variables (SV), in one variable, and in neither. With $d_{-1}(w)=\delta(1-w)$, $d_k(w)=[\ln^k(1-w)/(1-w)]_+$ for $k\ge0$, $d_k^x=d_k(x')$ and $d_l^z=d_l(z')$, we write at $\mu_R=\mu_F=\mu_D=Q$, suppressing channel and projection labels,
\begin{equation}
 C^{(3)}=\!\!\sum_{k,l=-1}^{k+l\le4}\!\!c_{kl}\,d_k^x d_l^z
 +\!\sum_{k=-1}^{4}\!\big(d_k^x E_k^z+E_k^x d_k^z\big)+R_{\rm reg}.
 \label{eq:endpoint-decomp}
\end{equation}
The directly calculated $c_{kl}$ occur only for $q_i\to q_i$ and carry $e_i^2$, with an additional $e_iS_1$ term in $c_{-1,-1}$. The longitudinal combination has no endpoint distributions. The functions $E_k^z$ and $E_k^x$ depend only on $z'$ and $x'$, respectively, and follow from the master-integral equations at $x'=1$ and $z'=1$. These functions and the two-variable remainder $R_{\rm reg}(x',z')$ are integrable, although they may contain endpoint logarithms.

The individual classes have poles up to $\eps^{-6}$. After coupling renormalization their sum has poles up to $\eps^{-3}$ only: the soft singularities and the collinear singularities of the unobserved partons cancel between real and virtual contributions. The remaining poles are collinear singularities of the incoming and of the fragmenting parton. Mass factorization with the space-like and time-like splitting functions through three loops~\cite{Moch:2004pa,Vogt:2004mw,Mitov:2006ic,Moch:2007tx,Almasy:2011eq,Chen:2020uvt} absorbs them into the PDFs and FFs and gives the finite $\MS$ coefficients~\EM{C}. Because the lower-order coefficients multiply these poles, N$^3$LO accuracy requires the NLO and NNLO coefficient functions beyond their finite parts, through $\eps^2$ and $\eps$, respectively; we computed both to these orders in the same framework.

For each of the 18 charge structures and both independent projections, the ordinary coefficient at $0<x',z'<1$ is assembled from $\sum_j r_j(x',z')G_j(x',z')$, where $G_j$ are the required Laurent coefficients of the RRR and RRV masters and $r_j$ are rational weights. We add the RVV and loop-induced terms and subtract the coupling and mass-factorization counterterms.

\section{Validation}
We test the rational reductions at independent kinematic points, compare master evaluations from complementary routes (including direct integration and auxiliary mass flow~\cite{Liu:2017jxz,Liu:2022chg}), and reproduce the NNLO results of Refs.~\cite{Goyal:2023zdi,Bonino:2024qbh,Goyal:2024emo}. The infrared poles are checked against the analytic mass-factorization prediction for all channels, both at interior evaluation points and on the endpoints. To test finite terms, we independently calculate the leading-fermionic colour contribution $C_F T_F^2 n_f^2$ of the quark non-singlet coefficient using a fermion-bubble representation. At leading power as $z'\to1$, we recover the product of the space-like hard function and the three-loop virtuality beam functions~\cite{Ebert:2020unb,Baranowski:2022vcn}. The soft-virtual coefficients reproduce Ref.~\cite{Goyal:2025bzf}. A further constraint, following from the fragmentation momentum sum rule, is
\begin{equation}
 \sum_b\int_0^1\dd z'\,z' C_{i,ab}^{(3)}(x',z')=c_{i,a}^{(3),\mathrm{DIS}}(x'),\label{eq:dis-sum}
\end{equation}
where the inclusive coefficient uses the same structure-function normalization. We verify this relation against the exact three-loop DIS coefficients~\cite{Moch:2004xu,Vermaseren:2005qc} at two interior $x'$ values for both projections. All tested charge structures agree within their numerical integration uncertainties; the interference structures $e_iS_1$ and $S_1^2$ are resolved less precisely. This provides a check of finite terms that is independent of pole cancellation. For convolutions with PDFs and FFs we interpolate the tabulated regular coefficients using analytic endpoint information, adding the distributions separately. Numerical uncertainties in the displayed predictions are estimated to be small compared with scale-variation uncertainties.

\begin{figure*}[t]
\centering
\includegraphics[width=0.98\textwidth]{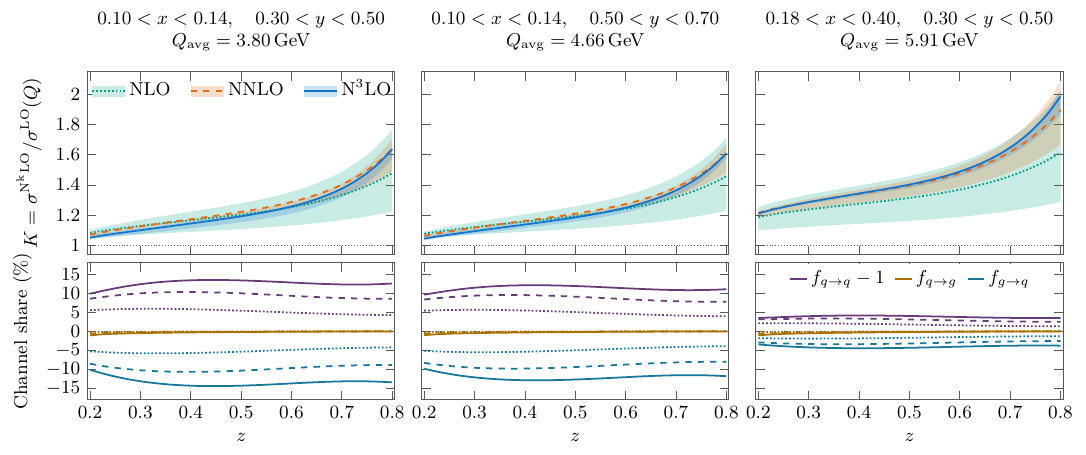}
\caption{Isoscalar $\pi^+$ production in three COMPASS $(x,y)$ bins, using CT18 NNLO PDFs and NPC23 NNLO FFs without a hadron-momentum cut. Curves connect the centres of 25 bins of width $\Delta z=0.025$. Upper panels show the SIDIS cross section at each order divided by LO at $\mu=Q$. Bands span the three common scales $\mu_R=\mu_F=\mu_D=Q/2,Q,2Q$. With $f_{a\to b}$ the channel fraction at the same order and $\mu=Q$, the lower panels show $f_{q\to q}-1$, $f_{q\to g}$ and $f_{g\to q}$ in percent. The omitted channels together account for at most $1.33\%$ at N$^3$LO.}
\label{fig:compass-orders}
\end{figure*}

\section{Phenomenological implications}
We illustrate the corrections with $\pi^+$ production at the EIC ($\sqrt{s}=141$ and $45$~GeV) and COMPASS. At each order we convolute the coefficient functions with the same central CT18 NNLO PDFs~\cite{Hou:2019efy} and NPC23 NNLO pion FFs~\cite{Gao:2025hlm}, so that differences isolate the hard-scattering corrections. We take five massless flavours and $\mu_R=\mu_F=\mu_D=Q$ centrally. Scale bands are obtained by common factor-two variation; independent variation of the three scales has a small effect on the EIC bands.

Figure~\ref{fig:eic} shows the EIC cross sections and their relative third-order corrections, $\delta^{(3)}=(\sigma^{\rm N^3LO}-\sigma^{\rm NNLO})/\sigma^{\rm NNLO}$. At $45$~GeV, the correction ranges from $-0.75\%$ for $0.1<x<0.2$ to $+8.20\%$ for $0.8<x<0.9$, reaching $+5.4\%$ in the latter bin at $141$~GeV. The common-scale uncertainty generally decreases at N$^3$LO, with the largest reduction at intermediate $z$. At $141$~GeV, for $0.4<z<0.5$, the band half-width decreases nearly sixfold, from $1.44\%$ at NNLO to $0.24\%$ at N$^3$LO. For $0.8<x<0.9$, it decreases from $8.3\%$ to $4.5\%$. All percentages are relative to the central NNLO result. At moderate fractions the small net correction can conceal competing quark and gluon contributions. At $141$~GeV, $x=0.2$, $y=0.3$ and $0.2<z<0.8$, the positive $u\to u$ increment is largely compensated by $u\to g$ and $g\to u$. Stability of the flavour sum thus does not establish the stability of individual channels. At $45$~GeV, for $0.8<x<0.9$, retaining only the soft-virtual and next-to-soft N$^3$LO terms~\cite{AhmedHasanRapakoulias:threshold} gives a correction of $+8.22\%$ relative to NNLO, close to the full $+8.20\%$. For the $z$ distribution at the same energy, the approximation differs from the full result by $0.9$--$3.1\%$ of the NNLO cross section.

At COMPASS (Fig.~\ref{fig:compass-orders}), the third-order contribution lowers the cross section at small $x$, taking it below the NNLO scale band at low $z$. At larger $x$ the correction becomes positive towards large $z$. The signed quark and gluon channel fractions reveal the cancellations underlying the net prediction. We also compare charged-pion multiplicities on proton and isoscalar targets~\cite{COMPASS:2024gje,COMPASS:2016xvm,COMPASS:2025bfn}, using the same-order inclusive DIS denominator and the experimental hadron-momentum cuts~\EM{A}. The median absolute N$^3$LO correction to these multiplicities is about $2\%$, smaller than the typical experimental and FF uncertainties. With the present NNLO FFs the predictions tend to lie above the data; changing the FF set can shift them more than the third-order correction. Resolving this discrepancy therefore requires more than the third-order hard correction alone, in particular FF determinations using higher-order theory. Electroweak and heavy-quark mass effects, consistently matched heavy-flavour evolution, and power corrections at fixed-target energies are outside our massless photon-exchange calculation. Fully consistent N$^3$LO fits also require four-loop PDF and FF evolution~\cite{McGowan:2022nag,NNPDF:2024nan}.

We compare our results with Ref.~\cite{Dong:2026uvw}, which uses transverse-momentum slicing. With matched inputs and kinematic selections, we compare $\delta^{(3)}$ using each calculation's own NNLO denominator. For COMPASS we assume a common DIS denominator across orders in Ref.~\cite{Dong:2026uvw}, as favoured by its lower-order ratios. At its published cutoff $\Delta=0.1$, our relative corrections are on average smaller by $0.2$--$1.5$ percentage points across the five distributions. The $z$ distributions have compatible shapes within the estimated reference uncertainties after accounting for these offsets. Finite-cutoff power corrections could account for the differences, but their origin is not established. The $x$ distribution at $45$~GeV still shows a shape discrepancy; our highest-$x$ result is independently supported by the threshold calculation~\cite{AhmedHasanRapakoulias:threshold}.

\section{Conclusions}
We have obtained the first direct analytic representation of the complete N$^3$LO photon-exchange unpolarized SIDIS coefficient functions, retaining both momentum fractions in all partonic channels without a slicing cutoff or a threshold truncation. The master integrals involve GPLs and iterated integrals with algebraic, elliptic and K3-type kernels, with boundary conditions constrained by the analytic threshold structure and supplemented by numerical inputs where necessary. Remarkably, a K3-associated period sector survives in the finite mass-factorized coefficients of both structure functions, after the physical charge sums in all seven channels for five-flavour QCD. Periods of K3 surfaces have previously entered post-Minkowskian gravitational-scattering observables~\cite{Klemm:2024bh,Driesse:2024cy,Bern:2026full5PM}; our result establishes their relevance also to a massless QCD hard-scattering process. The complete result reveals limitations of threshold approximations and sizeable cancellations between partonic channels; for COMPASS multiplicities, fragmentation uncertainties generally dominate. This calculation brings a new class of analytic functions into precision QCD and provides the hard-scattering input for higher-order determinations of the flavour and fragmentation structure of hadrons at the EIC.

\section*{Acknowledgments}
We thank V.~Ravindran for useful discussions and for reading the manuscript.
We thank A.~Chakraborty for comments on the manuscript and for a brief collaboration.
The work of T.A. is supported by the Deutsche Forschungsgemeinschaft (DFG) through Research Unit FOR2926, Next Generation Perturbative QCD for Hadron Structure: Preparing for the Electron-Ion Collider, project number 409651613.
The work of S.M.H. is supported by the Academic Research Sabbatical Program (ARSP) of the University of Regensburg.
The authors gratefully acknowledge the computational and data resources provided by the Leibniz Supercomputing Centre (www.lrz.de) under project pn93no.

\section*{AI use disclosure}
Claude Fable~5.2 (Anthropic) and ChatGPT~6.2 (OpenAI) were used to streamline parts of the computation and in drafting and polishing the text. The authors directed this use, checked the output, and take full responsibility for the content of this Letter.

\section*{Data availability}
The Mathematica notebook of Ref.~\cite{AhmedHasan:zenodo} gives the analytic expressions for all 36 charge components of $C^{(3)}_{i,ab}$ for $i=1,2$ at $\mu_R=\mu_F=\mu_D=Q$ in terms of GPLs and FrobInt functions, together with their definitions.
\bibliography{refs}
\clearpage
\onecolumngrid
\section*{End Matter}
\begin{center}
\makeatletter\def\@captype{figure}\makeatother
\sbox{\cutsbox}{\input{figures/cuts.tex}}
\scalebox{0.85}{\usebox{\cutsbox}}
\caption{Representative third-order cuts. Solid, curly and wavy lines denote quarks, gluons and photons; the dashed line cuts the final state. The dot on the cut identifies the fragmenting parton, a quark in (a)--(d) and a gluon in (e). Blobs carry amplitude loop orders. The RVV sector also includes the one-loop square, and the VVV sector the one-loop--two-loop interference.}
\label{fig:cuts}
\end{center}
\twocolumngrid
\input{endmatter.tex}
\end{document}

%% file: figures/cuts.tex
\begin{tikzpicture}[x=1cm,y=1cm,font=\small,
 tag/.style={circle,fill=teal!70!black,inner sep=1.4pt},
 amp/.style={circle,draw,fill=black!6,minimum size=6.8mm,inner sep=0pt},
 cut/.style={gray,densely dashed,thin}]
\begin{feynman}
\foreach \pos/\n/\loops/\title/\formula in {
 0/4/0/{(a) Triple real}/{|\mathcal M_4^{(0)}|^2},
 3.38/3/1/{(b) Double real--virtual}/{2\,\mathrm{Re}(\mathcal M_3^{(1)}\mathcal M_3^{(0)*})},
 6.76/2/2/{(c) Real--double virtual}/{2\,\mathrm{Re}(\mathcal M_2^{(2)}\mathcal M_2^{(0)*})},
 10.14/1/3/{(d) Triple virtual}/{2\,\mathrm{Re}(\mathcal M_1^{(3)}\mathcal M_1^{(0)*})}}
{
 \begin{scope}[xshift=\pos cm]
  \node[anchor=south,align=center,text width=3.1cm] at (1.55,1.66) {\title};
  \node[amp] (a\loops) at (0.65,0) {$\loops$};
  \node[amp] (b\loops) at (2.45,0) {$0$};
  \draw[photon] (0,0.65)--(a\loops);
  \draw[photon] (b\loops)--(3.1,0.65);
  \node[anchor=south west,inner sep=1pt] at (0,0.7) {$\gamma^*$};
  \node[anchor=south east,inner sep=1pt] at (3.1,0.7) {$\gamma^*$};
  \draw[fermion] (0,-0.65)--(a\loops);
  \draw[fermion] (b\loops)--(3.1,-0.65);
  \node[anchor=north west,inner sep=1pt] at (0,-0.7) {$q$};
  \node[anchor=north east,inner sep=1pt] at (3.1,-0.7) {$q$};
  \draw[cut] (1.55,-0.98)--(1.55,1.43);
  \draw[fermion] (a\loops) to[out=70,in=110] node[pos=.5,tag] {} (b\loops);
  \node[anchor=south,teal!70!black] at (1.55,1.02) {$D_q^h$};
  \ifnum\n>1
   \draw[gluon] (a\loops) to[out=-62,in=-118] (b\loops);
  \fi
  \ifnum\n>2
   \draw[gluon] (a\loops) to[out=-22,in=-158] (b\loops);
  \fi
  \ifnum\n>3
   \draw[gluon] (a\loops) to[out=24,in=156] (b\loops);
  \fi
  \node[anchor=north] at (1.55,-1.08) {$\formula$};
 \end{scope}
}
\begin{scope}[xshift=13.52cm]
 \node[anchor=south,align=center,text width=3.1cm] at (1.55,1.66) {(e) Loop-induced square};
 \coordinate (l1) at (.55,.46);\coordinate (l2) at (1.05,.46);
 \coordinate (l3) at (1.05,-.46);\coordinate (l4) at (.55,-.46);
 \coordinate (r1) at (2.05,.46);\coordinate (r2) at (2.55,.46);
 \coordinate (r3) at (2.55,-.46);\coordinate (r4) at (2.05,-.46);
 \draw[fermion] (l1)--(l2);\draw[fermion] (l2)--(l3);
 \draw[fermion] (l3)--(l4);\draw[fermion] (l4)--(l1);
 \draw[fermion] (r1)--(r2);\draw[fermion] (r2)--(r3);
 \draw[fermion] (r3)--(r4);\draw[fermion] (r4)--(r1);
 \draw[photon] (0,.8)--(l1);\draw[photon] (r2)--(3.1,.8);
 \node[anchor=south west,inner sep=1pt] at (0,.85) {$\gamma^*$};
 \node[anchor=south east,inner sep=1pt] at (3.1,.85) {$\gamma^*$};
 \draw[gluon] (0,-.8)--(l4);\draw[gluon] (r3)--(3.1,-.8);
 \node[anchor=north west,inner sep=1pt] at (0,-.85) {$g$};
 \node[anchor=north east,inner sep=1pt] at (3.1,-.85) {$g$};
 \draw[cut] (1.55,-.98)--(1.55,1.43);
 \draw[gluon] (l2) to[out=55,in=125] node[pos=.5,tag] {} (r1);
 \draw[gluon] (l3) to[out=-45,in=-135] (r4);

 \node[anchor=south,teal!70!black] at (1.55,1.02) {$D_g^h$};
 \node at (.8,0) {$q$};\node at (2.3,0) {$q$};
 \node[anchor=north] at (1.55,-1.08) {$|\mathcal M_{\gamma^*g\to gg}^{(1)}|^2$};
\end{scope}
\end{feynman}
\end{tikzpicture}

%% file: endmatter.tex
\emhead{A}{Conventions and inputs}
We neglect lepton and target masses in the hard scattering. For the numerical convolutions we tabulate $C_{1,ab}$ and the longitudinal projection $L_{ab}=2x'(C_{2,ab}-C_{1,ab})$.

In Fig.~\ref{fig:eic}, the scale-band half-width is the maximum absolute deviation from the central prediction at $\mu=Q$ when the common scale is varied to $Q/2$ and $2Q$. Refining the interpolation grid for the regular parts of the coefficient functions in $x'$ and $z'$ from 360 to $10\,000$ points changed the N$^3$LO scale-band half-width in every EIC bin by less than $0.07\%$ of its original value. We kept the endpoint treatment fixed. The shift in every tested bin prediction was smaller than its estimated interpolation uncertainty.

At $\sqrt{s}=141$~GeV and $0.4<z<0.5$, the N$^3$LO half-width is $0.241\%$ of the central NNLO cross section. Its estimated numerical uncertainty is $0.0023$ percentage points, less than $1\%$ of the half-width itself. This estimate accounts for correlations arising from the same coefficient functions entering the predictions at different scales.

Varying $\mu_R$, $\mu_F$ and $\mu_D$ independently over $\{Q/2,Q,2Q\}$ with no two scales differing by more than a factor of two gives 15 choices. In this bin the half-width then decreases by a factor of $5.86$ from NNLO to N$^3$LO. The full 15-point envelopes narrow in all 32 EIC bins.

We use the central members of the CT18 NNLO and NPC23 NNLO $\pi^+$ sets and the three-loop running coupling of the PDF set, with $\alpha_s(M_Z)=0.118$. For COMPASS we use $\sqrt{s}=17.3$~GeV on protons and $Q^2=2M E_\mu xy$ with $E_\mu=160$~GeV on the isoscalar target, where $M$ is the proton mass. In Fig.~\ref{fig:compass-orders}, $Q_{\rm avg}=\sqrt{s\,x_{\rm mid} y_{\rm mid}}$ uses $s=M^2+2ME_\mu+m_\mu^2$. The proton distribution compared with Ref.~\cite{Dong:2026uvw} uses $0.18<x<0.40$, $0.3<y<0.5$ and $0.20<z<0.75$. For a multiplicity bin $B=B_{xy}\times B_z$, the SIDIS cross section integrated over $B$ is divided by the bin width in $z$ and by the inclusive DIS cross section of the same order integrated over $B_{xy}$. The hadron-momentum cuts restrict $y$ in each $z$ bin, identically in numerator and denominator. Isoscalar PDFs use $(f^p+f^n)/2$ with isospin symmetry and no nuclear corrections; negative-pion FFs follow by charge conjugation. PDF and FF uncertainties use the relative Hessian variations at LO, rescaled to each order and checked against explicit member convolutions. We use $x\ge0.1$, $Q^2>1~\mathrm{GeV}^2$, $W>5~\mathrm{GeV}$, with $W^2=(P+q)^2$, and the published hadron-momentum cuts. Scale bands that sample scales below the start of the PDF or FF grids are indicative.

\begin{table}[b]
\caption{Charge and colour factors of the 18 coefficients at $\mu_R=\mu_F=\mu_D=Q$, the same for $C^{(3)}_{1,ab}$ and $L^{(3)}_{ab}$, with
$\mathcal N=\{C_F^3,\,C_F^2C_A,\,C_FC_A^2,\,C_F^2T_Fn_f,\,C_FC_AT_Fn_f\}$,
$\mathcal P=\{C_F^2T_F,\,C_FC_AT_F,\,C_FT_F^2n_f\}$, $d_R=d^{abc}d^{abc}/N_c$, $d^{abc}=2\operatorname{tr}(\{T^a,T^b\}T^c)$ for fundamental generators $T^a$ normalized by $\operatorname{tr}(T^aT^b)=T_F\delta^{ab}$, and $j\neq i$.}
\label{tab:colour}
\begin{ruledtabular}
\begin{tabular}{lll}
$a\to b$ & Charge & Colour factors\\
\hline
$q_i\to q_i$ & $e_i^2$ & $\mathcal N$, $\mathcal P$, $d_R$, $C_FT_F^2n_f^2$\\
 & $S_2$;\ \ $e_iS_1$ & $\mathcal P$;\ \ $d_R$\\
$q_i\to\bar q_i$ & $e_i^2$ & $\mathcal N$, $\mathcal P$, $d_R$\\
$q_i\to q_j,\bar q_j$ & $e_i^2$, $e_j^2$, $e_ie_j$ & $\mathcal P$, $d_R$ (each)\\
$q_i\to g$ & $e_i^2$ & $\mathcal N$\\
 & $S_2$;\ \ $e_iS_1$ & $C_F^2T_F$, $C_FC_AT_F$;\ \ $d_R$\\
$g\to q_i$ & $e_i^2$ & $C_F^2T_F$, $C_FC_AT_F$, $C_A^2T_F$,\\
 & & $C_FT_F^2n_f$, $C_AT_F^2n_f$\\
 & $S_2$;\ \ $e_iS_1$ & $C_FT_F^2$, $C_AT_F^2$;\ \ $T_Fd_R/C_F$\\
$g\to g$ & $S_2$ & $C_F^2T_F$, $C_FC_AT_F$, $C_A^2T_F$, $C_AT_F^2n_f$\\
 & $S_1^2$ & $T_Fd_R/C_F$\\
\end{tabular}
\end{ruledtabular}
\end{table}

\emhead{B}{Endpoint distributions and K3 test}
The singular threshold factors generate distributions through
\begin{equation}
 u^{-1-\eta\eps}=-\frac{d_{-1}(x')}{\eta\eps}
 +\sum_{k=0}^{\infty}\frac{(-\eta\eps)^k}{k!}d_k(x'),
 \label{eq:plus}
\end{equation}
where $u=1-x'$, $\eta\ne0$ is the exponent coefficient, and analogously for $v=1-z'$. The loop-induced square uses the amplitude of Ref.~\cite{Gehrmann:2023zpz}.

For the K3 survival test fix $z'=2/7$ and $X_0=(8/13,2/7)$. Let $\mathsf L,\mathsf A$ denote the monodromy matrices of loops around $x'=0$ and the root $\alpha_*\simeq0.742175$ of $3136x'^4+38939x'^2-22400$, based at $X_0$. Interval continuation from exact soft-corner values establishes excitation of the RRR period; exact modular tests establish nonvanishing of its projection onto the finite coefficients. The test uses $r(X_0)(\mathsf A-I)^2\mathsf L Y(X_0)$, where $r$ is the finite coefficient row, $Y$ the master Laurent vector and $I$ the identity matrix. It includes the coupled sectors; the remaining contributions have no such branch factor. The trace $|\mathrm{tr}[(\mathsf A-I)\mathsf L]|\simeq6$ on the tested homogeneous sector exceeds the finite-group bound of 2 for the rank-one reflection test of GPLs with algebraic letters. Further trace tests show that the simple constituent of the monodromy representation that carries this reflection has dimension at least four and is not, on any finite algebraic cover, the tensor product of the period systems of two elliptic curves with their integral lattices. They do not exclude tensor products of arbitrary rank-two systems or constructions with higher products and subquotients. A rational invariant-subspace identity gives the cancellation for the second RRR block. Details will be given in Ref.~\cite{AhmedHasan:masters}.

\emhead{C}{Renormalization and mass factorization}
In the $\MS$ scheme, suppressing projection and flavour labels, $C_A=N_c$, $C_F=(N_c^2-1)/(2N_c)$, $T_F=1/2$ for $SU(N_c)$, and $n_f$ counts massless flavours. Define $\beta_0,\beta_1$ by
\begin{equation*}
 \frac{\dd\as}{\dd\ln\mu^2}=-\eps\as-\beta_0\as^2-\beta_1\as^3+O(\as^4),
\end{equation*}
with $\beta_0=(11C_A-4T_Fn_f)/3$ and $\beta_1=34C_A^2/3-(20C_A/3+4C_F)T_Fn_f$, where $\mu$ is the running scale. Let $W^{(n)}(\eps)$ denote the bare partonic coefficient of $(\hat a_sS_\eps Q^{-2\eps})^n$, summed over all real and virtual contributions, with $\hat a_s$ the bare expansion parameter and $S_\eps=(4\pi)^\eps e^{-\eps\gamma_E}$ ($\gamma_E$ is Euler's constant). Coupling renormalization is specified by $\hat a_sS_\eps=\as(\mu_R)\mu_R^{2\eps}Z_a$, with $Z_a=1-\beta_0\as/\eps+[\beta_0^2/\eps^2-\beta_1/(2\eps)]\as^2+O(\as^3)$. The coefficients $R^{(n)}(\eps)$ after coupling renormalization at $\mu_R=Q$ satisfy $R^{(1)}=W^{(1)}$ and
\begin{align}
 R^{(2)}&=W^{(2)}-\frac{\beta_0}{\eps}W^{(1)},\nonumber\\
 R^{(3)}&=W^{(3)}-\frac{2\beta_0}{\eps}W^{(2)}
 +\Big(\frac{\beta_0^2}{\eps^2}-\frac{\beta_1}{2\eps}\Big)W^{(1)}.
\end{align}
The remaining collinear poles are removed by space-like (S) and time-like (T) transition functions $\Gamma^{\rm S,T}$,
\begin{equation}
 R_{ab}=\sum_{c,d}\Gamma^{\rm S}_{ca}\otimes_{x'}C_{cd}\otimes_{z'}\Gamma^{\rm T}_{bd},
 \label{eq:massfact}
\end{equation}
where $R$ and $C$ denote the perturbative series of the coupling-renormalized and mass-factorized coefficients, respectively; the latter is finite as $\eps\to0$. The first index of $\Gamma^{\rm S}_{ca}$ and of $\Gamma^{\rm T}_{bd}$ is the daughter parton, as for the splitting functions below Eq.~(\ref{eq:rge}). For common scales $\mu_R=\mu_F=\mu_D=Q$, expand $\Gamma=1+\sum_{n\ge1}\as^n\Gamma^{(n)}$, with $\Gamma^{(0)}=1$ the convolution identity (diagonal in flavour). Write the splitting-function matrices as $P^{\rm S,T}=\sum_{n\ge0}\as^{n+1}P_n^{\rm S,T}$, with $P_n^{\rm S,T}$ the $(n+1)$-loop kernels. The evolution equations $\dd\Gamma^{\rm S}/\dd\ln\mu_F^2=P^{\rm S}\otimes\Gamma^{\rm S}$ and $\dd\Gamma^{\rm T}/\dd\ln\mu_D^2=\Gamma^{\rm T}\otimes P^{\rm T}$ give, suppressing the space-like label,
\begin{align}
 \Gamma^{(1)}={}&-\frac{P_0}{\eps},\qquad
 \Gamma^{(2)}=\frac{P_0^2+\beta_0P_0}{2\eps^2}-\frac{P_1}{2\eps},\nonumber\\
 \Gamma^{(3)}={}&-\frac{P_0^3+3\beta_0P_0^2+2\beta_0^2P_0}{6\eps^3}-\frac{P_2}{3\eps}\nonumber\\
 &+\frac{2P_1P_0+P_0P_1+2\beta_0P_1+2\beta_1P_0}{6\eps^2}.
 \label{eq:gammas}
\end{align}
Products are ordered flavour-matrix convolutions in the indicated momentum fraction; the order is reversed for $\Gamma^{\rm T}$. For the longitudinal projection $L_{ab}$ defined in \EM{A}, replace $P_i^{\rm S}(w)$ by $wP_i^{\rm S}(w)$, where $w$ is the kernel momentum fraction; the time-like kernels are unchanged. At the common scales, Eq.~(\ref{eq:massfact}) gives
\begin{equation}
 C^{(3)}=R^{(3)}-\sum_{\substack{r,s,t\ge0\\r+s+t=3,\ s<3}}
 \Gamma^{{\rm S},(r)}\otimes_{x'} C^{(s)}\otimes_{z'}\Gamma^{{\rm T},(t)}.
 \label{eq:c3}
\end{equation}
The flavour indices are contracted as in Eq.~(\ref{eq:massfact}). The counterterm has at most triple poles, fixed by lower-order coefficient functions and the splitting functions. Thus the $\eps^{-6}$ to $\eps^{-4}$ poles cancel within $R^{(3)}$ and the remaining poles cancel against the counterterm. Let $[F]_k$ denote the Laurent coefficient of $\eps^k$ of any function $F$ and $\mathcal A_i F=P_i^{\rm S}\otimes_{x'}F+F\otimes_{z'}P_i^{\rm T}$ the sum of the two kernel actions ($\mathcal A_0^2$ denotes composition). With an $\eps$-independent Born coefficient as in Sec.~II, the finite part is
\begin{align}
 C^{(3)}={}&[W^{(3)}]_0-(2\beta_0-\mathcal A_0)[R^{(2)}]_1
 -\tfrac12(\beta_1-\mathcal A_1)[C^{(1)}]_1\nonumber\\
 &-\big(\beta_0^2+\tfrac12\beta_0\mathcal A_0-\tfrac12\mathcal A_0^2\big)[C^{(1)}]_2 .
 \label{eq:finite}
\end{align}
The three-loop kernels $P_2^{\rm S,T}$ occur directly only in the single-pole Born counterterms and hence do not enter the finite part at the common scales with the Born normalization of Sec.~II. We include the corrected time-like quark-gluon kernel~\cite{Chen:2020uvt}. The scale logarithms of the coefficients $C_{ab}$ in Eq.~(\ref{eq:factorization}) follow from
\begin{align}
 \frac{\partial C_{ab}}{\partial\ln\mu_F^2}&=-\sum_cP^{\rm S}_{ca}\otimes_{x'}C_{cb},\nonumber\\
 \frac{\partial C_{ab}}{\partial\ln\mu_D^2}&=-\sum_cC_{ac}\otimes_{z'}P^{\rm T}_{bc},
 \label{eq:rge}
\end{align}
and the running of $\as(\mu_R)$. Here the kernels use $\as(\mu_F)$ and $\as(\mu_D)$, respectively, and the flavour index $c$ runs over all partons. The index convention is fixed by $\dd f_c/\dd\ln\mu_F^2=\sum_aP^{\rm S}_{ca}\otimes f_a$ and $\dd D^h_c/\dd\ln\mu_D^2=\sum_bP^{\rm T}_{bc}\otimes D^h_b$.

%% file: main.bbl
\begin{thebibliography}{81}%
\makeatletter
\providecommand \@ifxundefined [1]{%
 \@ifx{#1\undefined}
}%
\providecommand \@ifnum [1]{%
 \ifnum #1\expandafter \@firstoftwo
 \else \expandafter \@secondoftwo
 \fi
}%
\providecommand \@ifx [1]{%
 \ifx #1\expandafter \@firstoftwo
 \else \expandafter \@secondoftwo
 \fi
}%
\providecommand \natexlab [1]{#1}%
\providecommand \enquote  [1]{``#1''}%
\providecommand \bibnamefont  [1]{#1}%
\providecommand \bibfnamefont [1]{#1}%
\providecommand \citenamefont [1]{#1}%
\providecommand \href@noop [0]{\@secondoftwo}%
\providecommand \href [0]{\begingroup \@sanitize@url \@href}%
\providecommand \@href[1]{\@@startlink{#1}\@@href}%
\providecommand \@@href[1]{\endgroup#1\@@endlink}%
\providecommand \@sanitize@url [0]{\catcode `\\12\catcode `\$12\catcode `\&12\catcode `\#12\catcode `\^12\catcode `\_12\catcode `\%12\relax}%
\providecommand \@@startlink[1]{}%
\providecommand \@@endlink[0]{}%
\providecommand \url  [0]{\begingroup\@sanitize@url \@url }%
\providecommand \@url [1]{\endgroup\@href {#1}{\urlprefix }}%
\providecommand \urlprefix  [0]{URL }%
\providecommand \Eprint [0]{\href }%
\providecommand \doibase [0]{https://doi.org/}%
\providecommand \selectlanguage [0]{\@gobble}%
\providecommand \bibinfo  [0]{\@secondoftwo}%
\providecommand \bibfield  [0]{\@secondoftwo}%
\providecommand \translation [1]{[#1]}%
\providecommand \BibitemOpen [0]{}%
\providecommand \bibitemStop [0]{}%
\providecommand \bibitemNoStop [0]{.\EOS\space}%
\providecommand \EOS [0]{\spacefactor3000\relax}%
\providecommand \BibitemShut  [1]{\csname bibitem#1\endcsname}%
\let\auto@bib@innerbib\@empty
\bibitem [{\citenamefont {Field}\ and\ \citenamefont {Feynman}(1978)}]{FieldFeynman:1978}%
  \BibitemOpen
  \bibfield  {author} {\bibinfo {author} {\bibfnamefont {R.~D.}\ \bibnamefont {Field}}\ and\ \bibinfo {author} {\bibfnamefont {R.~P.}\ \bibnamefont {Feynman}},\ }\bibfield  {title} {\bibinfo {title} {{A parametrization of the properties of quark jets}},\ }\href@noop {} {\bibfield  {journal} {\bibinfo  {journal} {Nucl. Phys. B}\ }\textbf {\bibinfo {volume} {136}},\ \bibinfo {pages} {1} (\bibinfo {year} {1978})}\BibitemShut {NoStop}%
\bibitem [{\citenamefont {Aschenauer}\ \emph {et~al.}(2019)\citenamefont {Aschenauer}, \citenamefont {Borsa}, \citenamefont {Sassot},\ and\ \citenamefont {Van~Hulse}}]{Aschenauer:2019kzf}%
  \BibitemOpen
  \bibfield  {author} {\bibinfo {author} {\bibfnamefont {E.~C.}\ \bibnamefont {Aschenauer}}, \bibinfo {author} {\bibfnamefont {I.}~\bibnamefont {Borsa}}, \bibinfo {author} {\bibfnamefont {R.}~\bibnamefont {Sassot}},\ and\ \bibinfo {author} {\bibfnamefont {C.}~\bibnamefont {Van~Hulse}},\ }\href {https://doi.org/10.1103/PhysRevD.99.094004} {\bibfield  {journal} {\bibinfo  {journal} {Phys. Rev. D}\ }\textbf {\bibinfo {volume} {99}},\ \bibinfo {pages} {094004} (\bibinfo {year} {2019})},\ \Eprint {https://arxiv.org/abs/1902.10663} {arXiv:1902.10663 [hep-ph]} \BibitemShut {NoStop}%
\bibitem [{\citenamefont {Airapetian}\ \emph {et~al.}(2013)\citenamefont {Airapetian} \emph {et~al.}}]{HERMES:2012uyd}%
  \BibitemOpen
  \bibfield  {author} {\bibinfo {author} {\bibfnamefont {A.}~\bibnamefont {Airapetian}} \emph {et~al.} (\bibinfo {collaboration} {HERMES}),\ }\bibfield  {title} {\bibinfo {title} {{Multiplicities of charged pions and kaons from semi-inclusive deep-inelastic scattering by the proton and the deuteron}},\ }\href {https://doi.org/10.1103/PhysRevD.87.074029} {\bibfield  {journal} {\bibinfo  {journal} {Phys. Rev. D}\ }\textbf {\bibinfo {volume} {87}},\ \bibinfo {pages} {074029} (\bibinfo {year} {2013})},\ \Eprint {https://arxiv.org/abs/1212.5407} {arXiv:1212.5407 [hep-ex]} \BibitemShut {NoStop}%
\bibitem [{\citenamefont {Adolph}\ \emph {et~al.}(2017)\citenamefont {Adolph} \emph {et~al.}}]{COMPASS:2016xvm}%
  \BibitemOpen
  \bibfield  {author} {\bibinfo {author} {\bibfnamefont {C.}~\bibnamefont {Adolph}} \emph {et~al.} (\bibinfo {collaboration} {COMPASS}),\ }\bibfield  {title} {\bibinfo {title} {{Multiplicities of charged pions and charged hadrons from deep-inelastic scattering of muons off an isoscalar target}},\ }\href {https://doi.org/10.1016/j.physletb.2016.09.042} {\bibfield  {journal} {\bibinfo  {journal} {Phys. Lett. B}\ }\textbf {\bibinfo {volume} {764}},\ \bibinfo {pages} {1} (\bibinfo {year} {2017})},\ \Eprint {https://arxiv.org/abs/1604.02695} {arXiv:1604.02695 [hep-ex]} \BibitemShut {NoStop}%
\bibitem [{\citenamefont {Alexeev}\ \emph {et~al.}(2025)\citenamefont {Alexeev} \emph {et~al.}}]{COMPASS:2024gje}%
  \BibitemOpen
  \bibfield  {author} {\bibinfo {author} {\bibfnamefont {G.~D.}\ \bibnamefont {Alexeev}} \emph {et~al.} (\bibinfo {collaboration} {COMPASS}),\ }\bibfield  {title} {\bibinfo {title} {{Multiplicities of positive and negative pions, kaons, and unidentified hadrons from deep-inelastic scattering of muons off a liquid hydrogen target}},\ }\href {https://doi.org/10.1103/q4rb-bhcg} {\bibfield  {journal} {\bibinfo  {journal} {Phys. Rev. D}\ }\textbf {\bibinfo {volume} {112}},\ \bibinfo {pages} {012002} (\bibinfo {year} {2025})},\ \Eprint {https://arxiv.org/abs/2410.12005} {arXiv:2410.12005 [hep-ex]} \BibitemShut {NoStop}%
\bibitem [{\citenamefont {Alexeev}\ \emph {et~al.}(2026)\citenamefont {Alexeev} \emph {et~al.}}]{COMPASS:2025bfn}%
  \BibitemOpen
  \bibfield  {author} {\bibinfo {author} {\bibfnamefont {G.~D.}\ \bibnamefont {Alexeev}} \emph {et~al.} (\bibinfo {collaboration} {COMPASS}),\ }\bibfield  {title} {\bibinfo {title} {{Addendum to multiplicities of charged pions, kaons and unidentified charged hadrons on an isoscalar target measured by COMPASS Collaboration}},\ }\href {https://doi.org/10.1016/j.physletb.2026.140266} {\bibfield  {journal} {\bibinfo  {journal} {Phys. Lett. B}\ }\textbf {\bibinfo {volume} {875}},\ \bibinfo {pages} {140266} (\bibinfo {year} {2026})},\ \Eprint {https://arxiv.org/abs/2512.23727} {arXiv:2512.23727 [hep-ex]} \BibitemShut {NoStop}%
\bibitem [{\citenamefont {Abdul~Khalek}\ \emph {et~al.}(2022{\natexlab{a}})\citenamefont {Abdul~Khalek} \emph {et~al.}}]{AbdulKhalek:2021gbh}%
  \BibitemOpen
  \bibfield  {author} {\bibinfo {author} {\bibfnamefont {R.}~\bibnamefont {Abdul~Khalek}} \emph {et~al.},\ }\bibfield  {title} {\bibinfo {title} {{Science Requirements and Detector Concepts for the Electron-Ion Collider}: {EIC Yellow Report}},\ }\href {https://doi.org/10.1016/j.nuclphysa.2022.122447} {\bibfield  {journal} {\bibinfo  {journal} {Nucl. Phys. A}\ }\textbf {\bibinfo {volume} {1026}},\ \bibinfo {pages} {122447} (\bibinfo {year} {2022}{\natexlab{a}})},\ \Eprint {https://arxiv.org/abs/2103.05419} {arXiv:2103.05419 [physics.ins-det]} \BibitemShut {NoStop}%
\bibitem [{\citenamefont {Altarelli}\ \emph {et~al.}(1979)\citenamefont {Altarelli}, \citenamefont {Ellis}, \citenamefont {Martinelli},\ and\ \citenamefont {Pi}}]{Altarelli:1979kv}%
  \BibitemOpen
  \bibfield  {author} {\bibinfo {author} {\bibfnamefont {G.}~\bibnamefont {Altarelli}}, \bibinfo {author} {\bibfnamefont {R.~K.}\ \bibnamefont {Ellis}}, \bibinfo {author} {\bibfnamefont {G.}~\bibnamefont {Martinelli}},\ and\ \bibinfo {author} {\bibfnamefont {S.-Y.}\ \bibnamefont {Pi}},\ }\bibfield  {title} {\bibinfo {title} {{Processes Involving Fragmentation Functions Beyond the Leading Order in QCD}},\ }\href {https://doi.org/10.1016/0550-3213(79)90062-2} {\bibfield  {journal} {\bibinfo  {journal} {Nucl. Phys. B}\ }\textbf {\bibinfo {volume} {160}},\ \bibinfo {pages} {301} (\bibinfo {year} {1979})}\BibitemShut {NoStop}%
\bibitem [{\citenamefont {Baier}\ and\ \citenamefont {Fey}(1979)}]{Baier:1979sp}%
  \BibitemOpen
  \bibfield  {author} {\bibinfo {author} {\bibfnamefont {R.}~\bibnamefont {Baier}}\ and\ \bibinfo {author} {\bibfnamefont {K.}~\bibnamefont {Fey}},\ }\bibfield  {title} {\bibinfo {title} {{FINITE CORRECTIONS TO QUARK FRAGMENTATION FUNCTIONS IN PERTURBATIVE QCD}},\ }\href {https://doi.org/10.1007/BF01545897} {\bibfield  {journal} {\bibinfo  {journal} {Z. Phys. C}\ }\textbf {\bibinfo {volume} {2}},\ \bibinfo {pages} {339} (\bibinfo {year} {1979})}\BibitemShut {NoStop}%
\bibitem [{\citenamefont {de~Florian}\ \emph {et~al.}(1998)\citenamefont {de~Florian}, \citenamefont {Stratmann},\ and\ \citenamefont {Vogelsang}}]{deFlorian:1997zj}%
  \BibitemOpen
  \bibfield  {author} {\bibinfo {author} {\bibfnamefont {D.}~\bibnamefont {de~Florian}}, \bibinfo {author} {\bibfnamefont {M.}~\bibnamefont {Stratmann}},\ and\ \bibinfo {author} {\bibfnamefont {W.}~\bibnamefont {Vogelsang}},\ }\bibfield  {title} {\bibinfo {title} {{QCD analysis of unpolarized and polarized Lambda baryon production in leading and next-to-leading order}},\ }\href {https://doi.org/10.1103/PhysRevD.57.5811} {\bibfield  {journal} {\bibinfo  {journal} {Phys. Rev. D}\ }\textbf {\bibinfo {volume} {57}},\ \bibinfo {pages} {5811} (\bibinfo {year} {1998})},\ \Eprint {https://arxiv.org/abs/hep-ph/9711387} {arXiv:hep-ph/9711387} \BibitemShut {NoStop}%
\bibitem [{\citenamefont {Abele}\ \emph {et~al.}(2021)\citenamefont {Abele}, \citenamefont {de~Florian},\ and\ \citenamefont {Vogelsang}}]{Abele:2021nyo}%
  \BibitemOpen
  \bibfield  {author} {\bibinfo {author} {\bibfnamefont {M.}~\bibnamefont {Abele}}, \bibinfo {author} {\bibfnamefont {D.}~\bibnamefont {de~Florian}},\ and\ \bibinfo {author} {\bibfnamefont {W.}~\bibnamefont {Vogelsang}},\ }\bibfield  {title} {\bibinfo {title} {{Approximate NNLO QCD corrections to semi-inclusive DIS}},\ }\href {https://doi.org/10.1103/PhysRevD.104.094046} {\bibfield  {journal} {\bibinfo  {journal} {Phys. Rev. D}\ }\textbf {\bibinfo {volume} {104}},\ \bibinfo {pages} {094046} (\bibinfo {year} {2021})},\ \Eprint {https://arxiv.org/abs/2109.00847} {arXiv:2109.00847 [hep-ph]} \BibitemShut {NoStop}%
\bibitem [{\citenamefont {Borsa}\ \emph {et~al.}(2022)\citenamefont {Borsa}, \citenamefont {Sassot}, \citenamefont {de~Florian}, \citenamefont {Stratmann},\ and\ \citenamefont {Vogelsang}}]{Borsa:2022ff}%
  \BibitemOpen
  \bibfield  {author} {\bibinfo {author} {\bibfnamefont {I.}~\bibnamefont {Borsa}}, \bibinfo {author} {\bibfnamefont {R.}~\bibnamefont {Sassot}}, \bibinfo {author} {\bibfnamefont {D.}~\bibnamefont {de~Florian}}, \bibinfo {author} {\bibfnamefont {M.}~\bibnamefont {Stratmann}},\ and\ \bibinfo {author} {\bibfnamefont {W.}~\bibnamefont {Vogelsang}},\ }\bibfield  {title} {\bibinfo {title} {{Towards a Global QCD Analysis of Fragmentation Functions at Next-to-Next-to-Leading Order Accuracy}},\ }\href {https://doi.org/10.1103/PhysRevLett.129.012002} {\bibfield  {journal} {\bibinfo  {journal} {Phys. Rev. Lett.}\ }\textbf {\bibinfo {volume} {129}},\ \bibinfo {pages} {012002} (\bibinfo {year} {2022})}\BibitemShut {NoStop}%
\bibitem [{\citenamefont {Abdul~Khalek}\ \emph {et~al.}(2022{\natexlab{b}})\citenamefont {Abdul~Khalek}, \citenamefont {Bertone}, \citenamefont {Khoudli},\ and\ \citenamefont {Nocera}}]{AbdulKhalek:2022laj}%
  \BibitemOpen
  \bibfield  {author} {\bibinfo {author} {\bibfnamefont {R.}~\bibnamefont {Abdul~Khalek}}, \bibinfo {author} {\bibfnamefont {V.}~\bibnamefont {Bertone}}, \bibinfo {author} {\bibfnamefont {A.}~\bibnamefont {Khoudli}},\ and\ \bibinfo {author} {\bibfnamefont {E.~R.}\ \bibnamefont {Nocera}} (\bibinfo {collaboration} {MAP (Multi-dimensional Analyses of Partonic distributions)}),\ }\bibfield  {title} {\bibinfo {title} {{Pion and kaon fragmentation functions at next-to-next-to-leading order}},\ }\href {https://doi.org/10.1016/j.physletb.2022.137456} {\bibfield  {journal} {\bibinfo  {journal} {Phys. Lett. B}\ }\textbf {\bibinfo {volume} {834}},\ \bibinfo {pages} {137456} (\bibinfo {year} {2022}{\natexlab{b}})},\ \Eprint {https://arxiv.org/abs/2204.10331} {arXiv:2204.10331 [hep-ph]} \BibitemShut {NoStop}%
\bibitem [{\citenamefont {Goyal}\ \emph {et~al.}(2024{\natexlab{a}})\citenamefont {Goyal}, \citenamefont {Moch}, \citenamefont {Pathak}, \citenamefont {Rana},\ and\ \citenamefont {Ravindran}}]{Goyal:2023zdi}%
  \BibitemOpen
  \bibfield  {author} {\bibinfo {author} {\bibfnamefont {S.}~\bibnamefont {Goyal}}, \bibinfo {author} {\bibfnamefont {S.-O.}\ \bibnamefont {Moch}}, \bibinfo {author} {\bibfnamefont {V.}~\bibnamefont {Pathak}}, \bibinfo {author} {\bibfnamefont {N.}~\bibnamefont {Rana}},\ and\ \bibinfo {author} {\bibfnamefont {V.}~\bibnamefont {Ravindran}},\ }\bibfield  {title} {\bibinfo {title} {{Next-to-Next-to-Leading Order QCD Corrections to Semi-Inclusive Deep-Inelastic Scattering}},\ }\href {https://doi.org/10.1103/PhysRevLett.132.251902} {\bibfield  {journal} {\bibinfo  {journal} {Phys. Rev. Lett.}\ }\textbf {\bibinfo {volume} {132}},\ \bibinfo {pages} {251902} (\bibinfo {year} {2024}{\natexlab{a}})},\ \Eprint {https://arxiv.org/abs/2312.17711} {arXiv:2312.17711 [hep-ph]} \BibitemShut {NoStop}%
\bibitem [{\citenamefont {Bonino}\ \emph {et~al.}(2024{\natexlab{a}})\citenamefont {Bonino}, \citenamefont {Gehrmann},\ and\ \citenamefont {Stagnitto}}]{Bonino:2024qbh}%
  \BibitemOpen
  \bibfield  {author} {\bibinfo {author} {\bibfnamefont {L.}~\bibnamefont {Bonino}}, \bibinfo {author} {\bibfnamefont {T.}~\bibnamefont {Gehrmann}},\ and\ \bibinfo {author} {\bibfnamefont {G.}~\bibnamefont {Stagnitto}},\ }\bibfield  {title} {\bibinfo {title} {{Semi-Inclusive Deep-Inelastic Scattering at Next-to-Next-to-Leading Order in QCD}},\ }\href {https://doi.org/10.1103/PhysRevLett.132.251901} {\bibfield  {journal} {\bibinfo  {journal} {Phys. Rev. Lett.}\ }\textbf {\bibinfo {volume} {132}},\ \bibinfo {pages} {251901} (\bibinfo {year} {2024}{\natexlab{a}})},\ \Eprint {https://arxiv.org/abs/2401.16281} {arXiv:2401.16281 [hep-ph]} \BibitemShut {NoStop}%
\bibitem [{\citenamefont {Goyal}\ \emph {et~al.}(2025)\citenamefont {Goyal}, \citenamefont {Lee}, \citenamefont {Moch}, \citenamefont {Pathak}, \citenamefont {Rana},\ and\ \citenamefont {Ravindran}}]{Goyal:2024emo}%
  \BibitemOpen
  \bibfield  {author} {\bibinfo {author} {\bibfnamefont {S.}~\bibnamefont {Goyal}}, \bibinfo {author} {\bibfnamefont {R.~N.}\ \bibnamefont {Lee}}, \bibinfo {author} {\bibfnamefont {S.-O.}\ \bibnamefont {Moch}}, \bibinfo {author} {\bibfnamefont {V.}~\bibnamefont {Pathak}}, \bibinfo {author} {\bibfnamefont {N.}~\bibnamefont {Rana}},\ and\ \bibinfo {author} {\bibfnamefont {V.}~\bibnamefont {Ravindran}},\ }\bibfield  {title} {\bibinfo {title} {{NNLO QCD corrections to unpolarized and polarized SIDIS}},\ }\href {https://doi.org/10.1103/PhysRevD.111.094007} {\bibfield  {journal} {\bibinfo  {journal} {Phys. Rev. D}\ }\textbf {\bibinfo {volume} {111}},\ \bibinfo {pages} {094007} (\bibinfo {year} {2025})},\ \Eprint {https://arxiv.org/abs/2412.19309} {arXiv:2412.19309 [hep-ph]} \BibitemShut {NoStop}%
\bibitem [{\citenamefont {Goyal}\ \emph {et~al.}(2024{\natexlab{b}})\citenamefont {Goyal}, \citenamefont {Lee}, \citenamefont {Moch}, \citenamefont {Pathak}, \citenamefont {Rana},\ and\ \citenamefont {Ravindran}}]{Goyal:2024pol}%
  \BibitemOpen
  \bibfield  {author} {\bibinfo {author} {\bibfnamefont {S.}~\bibnamefont {Goyal}}, \bibinfo {author} {\bibfnamefont {R.~N.}\ \bibnamefont {Lee}}, \bibinfo {author} {\bibfnamefont {S.-O.}\ \bibnamefont {Moch}}, \bibinfo {author} {\bibfnamefont {V.}~\bibnamefont {Pathak}}, \bibinfo {author} {\bibfnamefont {N.}~\bibnamefont {Rana}},\ and\ \bibinfo {author} {\bibfnamefont {V.}~\bibnamefont {Ravindran}},\ }\bibfield  {title} {\bibinfo {title} {Next-to-next-to-leading order qcd corrections to polarized semi-inclusive deep-inelastic scattering},\ }\href {https://doi.org/10.1103/PhysRevLett.133.211905} {\bibfield  {journal} {\bibinfo  {journal} {Phys. Rev. Lett.}\ }\textbf {\bibinfo {volume} {133}},\ \bibinfo {pages} {211905} (\bibinfo {year} {2024}{\natexlab{b}})},\ \Eprint {https://arxiv.org/abs/2404.09959} {arXiv:2404.09959 [hep-ph]} \BibitemShut {NoStop}%
\bibitem [{\citenamefont {Bonino}\ \emph {et~al.}(2024{\natexlab{b}})\citenamefont {Bonino}, \citenamefont {Gehrmann}, \citenamefont {L{\"o}chner}, \citenamefont {Sch{\"o}nwald},\ and\ \citenamefont {Stagnitto}}]{Bonino:2024wgg}%
  \BibitemOpen
  \bibfield  {author} {\bibinfo {author} {\bibfnamefont {L.}~\bibnamefont {Bonino}}, \bibinfo {author} {\bibfnamefont {T.}~\bibnamefont {Gehrmann}}, \bibinfo {author} {\bibfnamefont {M.}~\bibnamefont {L{\"o}chner}}, \bibinfo {author} {\bibfnamefont {K.}~\bibnamefont {Sch{\"o}nwald}},\ and\ \bibinfo {author} {\bibfnamefont {G.}~\bibnamefont {Stagnitto}},\ }\bibfield  {title} {\bibinfo {title} {{Polarized Semi-Inclusive Deep-Inelastic Scattering at Next-to-Next-to-Leading Order in QCD}},\ }\href {https://doi.org/10.1103/PhysRevLett.133.211904} {\bibfield  {journal} {\bibinfo  {journal} {Phys. Rev. Lett.}\ }\textbf {\bibinfo {volume} {133}},\ \bibinfo {pages} {211904} (\bibinfo {year} {2024}{\natexlab{b}})},\ \Eprint {https://arxiv.org/abs/2404.08597} {arXiv:2404.08597 [hep-ph]} \BibitemShut {NoStop}%
\bibitem [{\citenamefont {Haug}\ and\ \citenamefont {Wunder}(2025)}]{HaugWunder:SIDIS}%
  \BibitemOpen
  \bibfield  {author} {\bibinfo {author} {\bibfnamefont {J.}~\bibnamefont {Haug}}\ and\ \bibinfo {author} {\bibfnamefont {F.}~\bibnamefont {Wunder}},\ }\bibfield  {title} {\bibinfo {title} {{Single-valued representation of unpolarized and polarized semi-inclusive deep inelastic scattering at next-to-next-to-leading order}},\ }\href {https://doi.org/10.1103/s8wt-hsxx} {\bibfield  {journal} {\bibinfo  {journal} {Phys. Rev. D}\ }\textbf {\bibinfo {volume} {112}},\ \bibinfo {pages} {114036} (\bibinfo {year} {2025})},\ \Eprint {https://arxiv.org/abs/2505.18109} {arXiv:2505.18109} \BibitemShut {NoStop}%
\bibitem [{\citenamefont {Gao}\ \emph {et~al.}(2025)\citenamefont {Gao}, \citenamefont {Shen}, \citenamefont {Xing}, \citenamefont {Zhao},\ and\ \citenamefont {Zhou}}]{Gao:2025hlm}%
  \BibitemOpen
  \bibfield  {author} {\bibinfo {author} {\bibfnamefont {J.}~\bibnamefont {Gao}}, \bibinfo {author} {\bibfnamefont {X.}~\bibnamefont {Shen}}, \bibinfo {author} {\bibfnamefont {H.}~\bibnamefont {Xing}}, \bibinfo {author} {\bibfnamefont {Y.}~\bibnamefont {Zhao}},\ and\ \bibinfo {author} {\bibfnamefont {B.}~\bibnamefont {Zhou}},\ }\bibfield  {title} {\bibinfo {title} {{Fragmentation Functions of Charged Hadrons at Next-to-Next-to-Leading Order and Constraints on the Proton Parton Distribution Functions}},\ }\href {https://doi.org/10.1103/mcwy-b221} {\bibfield  {journal} {\bibinfo  {journal} {Phys. Rev. Lett.}\ }\textbf {\bibinfo {volume} {135}},\ \bibinfo {pages} {041902} (\bibinfo {year} {2025})},\ \Eprint {https://arxiv.org/abs/2502.17837} {arXiv:2502.17837 [hep-ph]} \BibitemShut {NoStop}%
\bibitem [{\citenamefont {Soleymaninia}\ \emph {et~al.}(2026)\citenamefont {Soleymaninia}, \citenamefont {Khanpour}, \citenamefont {Spiesberger}, \citenamefont {Azizi}, \citenamefont {Klasen},\ and\ \citenamefont {Hashamipour}}]{Soleymaninia:2026edd}%
  \BibitemOpen
  \bibfield  {author} {\bibinfo {author} {\bibfnamefont {M.}~\bibnamefont {Soleymaninia}}, \bibinfo {author} {\bibfnamefont {H.}~\bibnamefont {Khanpour}}, \bibinfo {author} {\bibfnamefont {H.}~\bibnamefont {Spiesberger}}, \bibinfo {author} {\bibfnamefont {M.}~\bibnamefont {Azizi}}, \bibinfo {author} {\bibfnamefont {M.}~\bibnamefont {Klasen}},\ and\ \bibinfo {author} {\bibfnamefont {H.}~\bibnamefont {Hashamipour}} (\bibinfo {collaboration} {HAPS}),\ }\bibfield  {title} {\bibinfo {title} {Modern determination of pion and kaon fragmentation functions from single-inclusive electron-positron annihilation and high-precision compass sidis multiplicities},\ }\href {https://doi.org/10.1103/tw9g-7q7x} {\bibfield  {journal} {\bibinfo  {journal} {Phys. Rev. D}\ }\textbf {\bibinfo {volume} {114}},\ \bibinfo {pages} {114009} (\bibinfo {year} {2026})},\ \Eprint {https://arxiv.org/abs/2606.16754} {arXiv:2606.16754 [hep-ph]} \BibitemShut {NoStop}%
\bibitem [{\citenamefont {Bonino}\ \emph {et~al.}(2025{\natexlab{a}})\citenamefont {Bonino}, \citenamefont {Gehrmann}, \citenamefont {L{\"o}chner}, \citenamefont {Sch{\"o}nwald},\ and\ \citenamefont {Stagnitto}}]{Bonino:2025EW}%
  \BibitemOpen
  \bibfield  {author} {\bibinfo {author} {\bibfnamefont {L.}~\bibnamefont {Bonino}}, \bibinfo {author} {\bibfnamefont {T.}~\bibnamefont {Gehrmann}}, \bibinfo {author} {\bibfnamefont {M.}~\bibnamefont {L{\"o}chner}}, \bibinfo {author} {\bibfnamefont {K.}~\bibnamefont {Sch{\"o}nwald}},\ and\ \bibinfo {author} {\bibfnamefont {G.}~\bibnamefont {Stagnitto}},\ }\bibfield  {title} {\bibinfo {title} {Neutral and charged current semi-inclusive deep-inelastic scattering at nnlo qcd},\ }\href {https://doi.org/10.1007/JHEP10(2025)016} {\bibfield  {journal} {\bibinfo  {journal} {JHEP}\ }\textbf {\bibinfo {volume} {10}},\ \bibinfo {pages} {016}},\ \Eprint {https://arxiv.org/abs/2506.19926} {arXiv:2506.19926 [hep-ph]} \BibitemShut {NoStop}%
\bibitem [{\citenamefont {Bonino}\ \emph {et~al.}(2026)\citenamefont {Bonino}, \citenamefont {Gehrmann}, \citenamefont {L{\"o}chner}, \citenamefont {Sch{\"o}nwald},\ and\ \citenamefont {Stagnitto}}]{Bonino:2025polEW}%
  \BibitemOpen
  \bibfield  {author} {\bibinfo {author} {\bibfnamefont {L.}~\bibnamefont {Bonino}}, \bibinfo {author} {\bibfnamefont {T.}~\bibnamefont {Gehrmann}}, \bibinfo {author} {\bibfnamefont {M.}~\bibnamefont {L{\"o}chner}}, \bibinfo {author} {\bibfnamefont {K.}~\bibnamefont {Sch{\"o}nwald}},\ and\ \bibinfo {author} {\bibfnamefont {G.}~\bibnamefont {Stagnitto}},\ }\bibfield  {title} {\bibinfo {title} {Polarized neutral and charged current semi-inclusive deep-inelastic scattering at nnlo in qcd},\ }\href {https://doi.org/10.1007/JHEP03(2026)109} {\bibfield  {journal} {\bibinfo  {journal} {JHEP}\ }\textbf {\bibinfo {volume} {03}},\ \bibinfo {pages} {109}},\ \Eprint {https://arxiv.org/abs/2510.00100} {arXiv:2510.00100 [hep-ph]} \BibitemShut {NoStop}%
\bibitem [{\citenamefont {Goyal}\ \emph {et~al.}(2026{\natexlab{a}})\citenamefont {Goyal}, \citenamefont {Moch}, \citenamefont {Pathak},\ and\ \citenamefont {Ravindran}}]{Goyal:2026EW}%
  \BibitemOpen
  \bibfield  {author} {\bibinfo {author} {\bibfnamefont {S.}~\bibnamefont {Goyal}}, \bibinfo {author} {\bibfnamefont {S.-O.}\ \bibnamefont {Moch}}, \bibinfo {author} {\bibfnamefont {V.}~\bibnamefont {Pathak}},\ and\ \bibinfo {author} {\bibfnamefont {V.}~\bibnamefont {Ravindran}},\ }\href@noop {} {\bibinfo {title} {Nnlo qcd corrections to unpolarized and polarized electroweak structure functions in semi-inclusive deep-inelastic scattering}} (\bibinfo {year} {2026}{\natexlab{a}}),\ \Eprint {https://arxiv.org/abs/2603.30012} {arXiv:2603.30012 [hep-ph]} \BibitemShut {NoStop}%
\bibitem [{\citenamefont {Bonino}\ \emph {et~al.}(2025{\natexlab{b}})\citenamefont {Bonino}, \citenamefont {Gehrmann}, \citenamefont {L{\"o}chner}, \citenamefont {Sch{\"o}nwald},\ and\ \citenamefont {Stagnitto}}]{Bonino:2025nu}%
  \BibitemOpen
  \bibfield  {author} {\bibinfo {author} {\bibfnamefont {L.}~\bibnamefont {Bonino}}, \bibinfo {author} {\bibfnamefont {T.}~\bibnamefont {Gehrmann}}, \bibinfo {author} {\bibfnamefont {M.}~\bibnamefont {L{\"o}chner}}, \bibinfo {author} {\bibfnamefont {K.}~\bibnamefont {Sch{\"o}nwald}},\ and\ \bibinfo {author} {\bibfnamefont {G.}~\bibnamefont {Stagnitto}},\ }\bibfield  {title} {\bibinfo {title} {Identified hadron production in deeply inelastic neutrino-nucleon scattering},\ }\href {https://doi.org/10.1103/rr84-wlt3} {\bibfield  {journal} {\bibinfo  {journal} {Phys. Rev. Lett.}\ }\textbf {\bibinfo {volume} {135}},\ \bibinfo {pages} {211902} (\bibinfo {year} {2025}{\natexlab{b}})},\ \Eprint {https://arxiv.org/abs/2504.05376} {arXiv:2504.05376 [hep-ph]} \BibitemShut {NoStop}%
\bibitem [{\citenamefont {Goyal}\ \emph {et~al.}(2026{\natexlab{b}})\citenamefont {Goyal}, \citenamefont {Lee}, \citenamefont {Moch}, \citenamefont {Pathak},\ and\ \citenamefont {Ravindran}}]{Goyal:2025QED}%
  \BibitemOpen
  \bibfield  {author} {\bibinfo {author} {\bibfnamefont {S.}~\bibnamefont {Goyal}}, \bibinfo {author} {\bibfnamefont {R.~N.}\ \bibnamefont {Lee}}, \bibinfo {author} {\bibfnamefont {S.-O.}\ \bibnamefont {Moch}}, \bibinfo {author} {\bibfnamefont {V.}~\bibnamefont {Pathak}},\ and\ \bibinfo {author} {\bibfnamefont {V.}~\bibnamefont {Ravindran}},\ }\bibfield  {title} {\bibinfo {title} {Next-to-next-to-leading order {QCD}$\otimes${QED} corrections to unpolarized and polarized semi-inclusive deep-inelastic scattering structure functions},\ }\href {https://doi.org/10.1103/d9b5-cgwg} {\bibfield  {journal} {\bibinfo  {journal} {Phys. Rev. D}\ }\textbf {\bibinfo {volume} {114}},\ \bibinfo {pages} {054008} (\bibinfo {year} {2026}{\natexlab{b}})},\ \Eprint {https://arxiv.org/abs/2510.18872} {arXiv:2510.18872 [hep-ph]} \BibitemShut {NoStop}%
\bibitem [{\citenamefont {Anderle}\ \emph {et~al.}(2013)\citenamefont {Anderle}, \citenamefont {Ringer},\ and\ \citenamefont {Vogelsang}}]{Anderle:2013resum}%
  \BibitemOpen
  \bibfield  {author} {\bibinfo {author} {\bibfnamefont {D.~P.}\ \bibnamefont {Anderle}}, \bibinfo {author} {\bibfnamefont {F.}~\bibnamefont {Ringer}},\ and\ \bibinfo {author} {\bibfnamefont {W.}~\bibnamefont {Vogelsang}},\ }\bibfield  {title} {\bibinfo {title} {{QCD resummation for semi-inclusive hadron production processes}},\ }\href {https://doi.org/10.1103/PhysRevD.87.034014} {\bibfield  {journal} {\bibinfo  {journal} {Phys. Rev. D}\ }\textbf {\bibinfo {volume} {87}},\ \bibinfo {pages} {034014} (\bibinfo {year} {2013})}\BibitemShut {NoStop}%
\bibitem [{\citenamefont {Abele}\ \emph {et~al.}(2022)\citenamefont {Abele}, \citenamefont {de~Florian},\ and\ \citenamefont {Vogelsang}}]{Abele:2022wuy}%
  \BibitemOpen
  \bibfield  {author} {\bibinfo {author} {\bibfnamefont {M.}~\bibnamefont {Abele}}, \bibinfo {author} {\bibfnamefont {D.}~\bibnamefont {de~Florian}},\ and\ \bibinfo {author} {\bibfnamefont {W.}~\bibnamefont {Vogelsang}},\ }\bibfield  {title} {\bibinfo {title} {{Threshold resummation at NLL3 accuracy and approximate N3LO corrections to semi-inclusive DIS}},\ }\href {https://doi.org/10.1103/PhysRevD.106.014015} {\bibfield  {journal} {\bibinfo  {journal} {Phys. Rev. D}\ }\textbf {\bibinfo {volume} {106}},\ \bibinfo {pages} {014015} (\bibinfo {year} {2022})},\ \Eprint {https://arxiv.org/abs/2203.07928} {arXiv:2203.07928 [hep-ph]} \BibitemShut {NoStop}%
\bibitem [{\citenamefont {Goyal}\ \emph {et~al.}(2026{\natexlab{c}})\citenamefont {Goyal}, \citenamefont {Moch}, \citenamefont {Pathak}, \citenamefont {Rana},\ and\ \citenamefont {Ravindran}}]{Goyal:2025bzf}%
  \BibitemOpen
  \bibfield  {author} {\bibinfo {author} {\bibfnamefont {S.}~\bibnamefont {Goyal}}, \bibinfo {author} {\bibfnamefont {S.-O.}\ \bibnamefont {Moch}}, \bibinfo {author} {\bibfnamefont {V.}~\bibnamefont {Pathak}}, \bibinfo {author} {\bibfnamefont {N.}~\bibnamefont {Rana}},\ and\ \bibinfo {author} {\bibfnamefont {V.}~\bibnamefont {Ravindran}},\ }\bibfield  {title} {\bibinfo {title} {{Soft and virtual corrections to semi-inclusive DIS up to four loops in QCD}},\ }\href {https://doi.org/10.1103/p81j-bq5t} {\bibfield  {journal} {\bibinfo  {journal} {Phys. Rev. D}\ }\textbf {\bibinfo {volume} {113}},\ \bibinfo {pages} {034004} (\bibinfo {year} {2026}{\natexlab{c}})},\ \Eprint {https://arxiv.org/abs/2506.24078} {arXiv:2506.24078 [hep-ph]} \BibitemShut {NoStop}%
\bibitem [{\citenamefont {Dong}\ \emph {et~al.}(2026{\natexlab{a}})\citenamefont {Dong}, \citenamefont {Fang}, \citenamefont {Gao}, \citenamefont {Li}, \citenamefont {Shao}, \citenamefont {Zhu},\ and\ \citenamefont {Zhu}}]{Dong:2026uvw}%
  \BibitemOpen
  \bibfield  {author} {\bibinfo {author} {\bibfnamefont {L.}~\bibnamefont {Dong}}, \bibinfo {author} {\bibfnamefont {S.}~\bibnamefont {Fang}}, \bibinfo {author} {\bibfnamefont {J.}~\bibnamefont {Gao}}, \bibinfo {author} {\bibfnamefont {H.~T.}\ \bibnamefont {Li}}, \bibinfo {author} {\bibfnamefont {D.~Y.}\ \bibnamefont {Shao}}, \bibinfo {author} {\bibfnamefont {H.~X.}\ \bibnamefont {Zhu}},\ and\ \bibinfo {author} {\bibfnamefont {Y.~J.}\ \bibnamefont {Zhu}},\ }\bibfield  {title} {\bibinfo {title} {{Two-Dimensional Transverse-Momentum Subtraction and Semi-Inclusive Deep-Inelastic Scattering at Next-to-Next-to-Next-to-Leading Order in QCD}},\ }\href {https://doi.org/10.1103/gnk4-8p43} {\bibfield  {journal} {\bibinfo  {journal} {Phys. Rev. Lett.}\ }\textbf {\bibinfo {volume} {137}},\ \bibinfo {pages} {151901} (\bibinfo {year} {2026}{\natexlab{a}})},\ \Eprint {https://arxiv.org/abs/2603.29673} {arXiv:2603.29673 [hep-ph]} \BibitemShut {NoStop}%
\bibitem [{\citenamefont {Dong}\ \emph {et~al.}(2026{\natexlab{b}})\citenamefont {Dong}, \citenamefont {Fang}, \citenamefont {Gao}, \citenamefont {Li}, \citenamefont {Shao}, \citenamefont {Zhou},\ and\ \citenamefont {Zhu}}]{Dong:2026pol}%
  \BibitemOpen
  \bibfield  {author} {\bibinfo {author} {\bibfnamefont {L.}~\bibnamefont {Dong}}, \bibinfo {author} {\bibfnamefont {S.}~\bibnamefont {Fang}}, \bibinfo {author} {\bibfnamefont {J.}~\bibnamefont {Gao}}, \bibinfo {author} {\bibfnamefont {H.~T.}\ \bibnamefont {Li}}, \bibinfo {author} {\bibfnamefont {D.~Y.}\ \bibnamefont {Shao}}, \bibinfo {author} {\bibfnamefont {B.}~\bibnamefont {Zhou}},\ and\ \bibinfo {author} {\bibfnamefont {Y.~J.}\ \bibnamefont {Zhu}},\ }\href {https://arxiv.org/abs/2609.13743} {\bibinfo {title} {{Polarized semi-inclusive deep-inelastic scattering at $\mathcal{O}(\alpha_s^3)$ in QCD}}} (\bibinfo {year} {2026}{\natexlab{b}}),\ \Eprint {https://arxiv.org/abs/2609.13743} {arXiv:2609.13743 [hep-ph]} \BibitemShut {NoStop}%
\bibitem [{\citenamefont {Ahmed}\ and\ \citenamefont {Hasan}(2026{\natexlab{a}})}]{AhmedHasan:zenodo}%
  \BibitemOpen
  \bibfield  {author} {\bibinfo {author} {\bibfnamefont {T.}~\bibnamefont {Ahmed}}\ and\ \bibinfo {author} {\bibfnamefont {S.~M.}\ \bibnamefont {Hasan}},\ }\href {https://doi.org/10.5281/zenodo.25620535} {\bibinfo {title} {{Semi-Inclusive Deep-Inelastic Scattering at Third Order in QCD: Analytic Coefficient Functions}}} (\bibinfo {year} {2026}{\natexlab{a}}),\ \bibinfo {note} {{Zenodo}, \url{https://doi.org/10.5281/zenodo.25620535}}\BibitemShut {NoStop}%
\bibitem [{\citenamefont {Nogueira}(1993)}]{Nogueira:1991ex}%
  \BibitemOpen
  \bibfield  {author} {\bibinfo {author} {\bibfnamefont {P.}~\bibnamefont {Nogueira}},\ }\bibfield  {title} {\bibinfo {title} {{Automatic Feynman Graph Generation}},\ }\href {https://doi.org/10.1006/jcph.1993.1074} {\bibfield  {journal} {\bibinfo  {journal} {J. Comput. Phys.}\ }\textbf {\bibinfo {volume} {105}},\ \bibinfo {pages} {279} (\bibinfo {year} {1993})}\BibitemShut {NoStop}%
\bibitem [{\citenamefont {Kuipers}\ \emph {et~al.}(2013)\citenamefont {Kuipers}, \citenamefont {Ueda}, \citenamefont {Vermaseren},\ and\ \citenamefont {Vollinga}}]{Kuipers:2012rf}%
  \BibitemOpen
  \bibfield  {author} {\bibinfo {author} {\bibfnamefont {J.}~\bibnamefont {Kuipers}}, \bibinfo {author} {\bibfnamefont {T.}~\bibnamefont {Ueda}}, \bibinfo {author} {\bibfnamefont {J.~A.~M.}\ \bibnamefont {Vermaseren}},\ and\ \bibinfo {author} {\bibfnamefont {J.}~\bibnamefont {Vollinga}},\ }\bibfield  {title} {\bibinfo {title} {{FORM version 4.0}},\ }\href {https://doi.org/10.1016/j.cpc.2012.12.028} {\bibfield  {journal} {\bibinfo  {journal} {Comput. Phys. Commun.}\ }\textbf {\bibinfo {volume} {184}},\ \bibinfo {pages} {1453} (\bibinfo {year} {2013})},\ \Eprint {https://arxiv.org/abs/1203.6543} {arXiv:1203.6543 [cs.SC]} \BibitemShut {NoStop}%
\bibitem [{\citenamefont {Ruijl}\ \emph {et~al.}(2017)\citenamefont {Ruijl}, \citenamefont {Ueda},\ and\ \citenamefont {Vermaseren}}]{Ruijl:2017dtg}%
  \BibitemOpen
  \bibfield  {author} {\bibinfo {author} {\bibfnamefont {B.}~\bibnamefont {Ruijl}}, \bibinfo {author} {\bibfnamefont {T.}~\bibnamefont {Ueda}},\ and\ \bibinfo {author} {\bibfnamefont {J.}~\bibnamefont {Vermaseren}},\ }\href@noop {} {\bibinfo {title} {{FORM version 4.2}}} (\bibinfo {year} {2017}),\ \Eprint {https://arxiv.org/abs/1707.06453} {arXiv:1707.06453 [hep-ph]} \BibitemShut {NoStop}%
\bibitem [{\citenamefont {Anastasiou}\ and\ \citenamefont {Melnikov}(2002)}]{Anastasiou:2002yz}%
  \BibitemOpen
  \bibfield  {author} {\bibinfo {author} {\bibfnamefont {C.}~\bibnamefont {Anastasiou}}\ and\ \bibinfo {author} {\bibfnamefont {K.}~\bibnamefont {Melnikov}},\ }\bibfield  {title} {\bibinfo {title} {{Higgs boson production at hadron colliders in NNLO QCD}},\ }\href {https://doi.org/10.1016/S0550-3213(02)00837-4} {\bibfield  {journal} {\bibinfo  {journal} {Nucl. Phys. B}\ }\textbf {\bibinfo {volume} {646}},\ \bibinfo {pages} {220} (\bibinfo {year} {2002})},\ \Eprint {https://arxiv.org/abs/hep-ph/0207004} {arXiv:hep-ph/0207004} \BibitemShut {NoStop}%
\bibitem [{\citenamefont {Ahmed}\ \emph {et~al.}(2017)\citenamefont {Ahmed}, \citenamefont {Banerjee}, \citenamefont {Dhani}, \citenamefont {Kumar}, \citenamefont {Mathews}, \citenamefont {Rana},\ and\ \citenamefont {Ravindran}}]{Ahmed:2016qhu}%
  \BibitemOpen
  \bibfield  {author} {\bibinfo {author} {\bibfnamefont {T.}~\bibnamefont {Ahmed}}, \bibinfo {author} {\bibfnamefont {P.}~\bibnamefont {Banerjee}}, \bibinfo {author} {\bibfnamefont {P.~K.}\ \bibnamefont {Dhani}}, \bibinfo {author} {\bibfnamefont {M.~C.}\ \bibnamefont {Kumar}}, \bibinfo {author} {\bibfnamefont {P.}~\bibnamefont {Mathews}}, \bibinfo {author} {\bibfnamefont {N.}~\bibnamefont {Rana}},\ and\ \bibinfo {author} {\bibfnamefont {V.}~\bibnamefont {Ravindran}},\ }\bibfield  {title} {\bibinfo {title} {{NNLO QCD corrections to the Drell{\textendash}Yan cross section in models of TeV-scale gravity}},\ }\href {https://doi.org/10.1140/epjc/s10052-016-4587-6} {\bibfield  {journal} {\bibinfo  {journal} {Eur. Phys. J. C}\ }\textbf {\bibinfo {volume} {77}},\ \bibinfo {pages} {22} (\bibinfo {year} {2017})},\ \Eprint {https://arxiv.org/abs/1606.08454} {arXiv:1606.08454 [hep-ph]} \BibitemShut {NoStop}%
\bibitem [{\citenamefont {Chetyrkin}\ and\ \citenamefont {Tkachov}(1981)}]{Chetyrkin:1981qh}%
  \BibitemOpen
  \bibfield  {author} {\bibinfo {author} {\bibfnamefont {K.~G.}\ \bibnamefont {Chetyrkin}}\ and\ \bibinfo {author} {\bibfnamefont {F.~V.}\ \bibnamefont {Tkachov}},\ }\bibfield  {title} {\bibinfo {title} {{Integration by parts: The algorithm to calculate $\beta$-functions in 4 loops}},\ }\href {https://doi.org/10.1016/0550-3213(81)90199-1} {\bibfield  {journal} {\bibinfo  {journal} {Nucl. Phys. B}\ }\textbf {\bibinfo {volume} {192}},\ \bibinfo {pages} {159} (\bibinfo {year} {1981})}\BibitemShut {NoStop}%
\bibitem [{\citenamefont {Laporta}(2000)}]{Laporta:2000dsw}%
  \BibitemOpen
  \bibfield  {author} {\bibinfo {author} {\bibfnamefont {S.}~\bibnamefont {Laporta}},\ }\bibfield  {title} {\bibinfo {title} {{High-precision calculation of multiloop Feynman integrals by difference equations}},\ }\href {https://doi.org/10.1142/S0217751X00002159} {\bibfield  {journal} {\bibinfo  {journal} {Int. J. Mod. Phys. A}\ }\textbf {\bibinfo {volume} {15}},\ \bibinfo {pages} {5087} (\bibinfo {year} {2000})},\ \Eprint {https://arxiv.org/abs/hep-ph/0102033} {arXiv:hep-ph/0102033} \BibitemShut {NoStop}%
\bibitem [{\citenamefont {Maierh{\"o}fer}\ \emph {et~al.}(2018)\citenamefont {Maierh{\"o}fer}, \citenamefont {Usovitsch},\ and\ \citenamefont {Uwer}}]{Maierhofer:2017gsa}%
  \BibitemOpen
  \bibfield  {author} {\bibinfo {author} {\bibfnamefont {P.}~\bibnamefont {Maierh{\"o}fer}}, \bibinfo {author} {\bibfnamefont {J.}~\bibnamefont {Usovitsch}},\ and\ \bibinfo {author} {\bibfnamefont {P.}~\bibnamefont {Uwer}},\ }\bibfield  {title} {\bibinfo {title} {{Kira{\textemdash}A Feynman integral reduction program}},\ }\href {https://doi.org/10.1016/j.cpc.2018.04.012} {\bibfield  {journal} {\bibinfo  {journal} {Comput. Phys. Commun.}\ }\textbf {\bibinfo {volume} {230}},\ \bibinfo {pages} {99} (\bibinfo {year} {2018})},\ \Eprint {https://arxiv.org/abs/1705.05610} {arXiv:1705.05610 [hep-ph]} \BibitemShut {NoStop}%
\bibitem [{\citenamefont {Klappert}\ \emph {et~al.}(2021)\citenamefont {Klappert}, \citenamefont {Lange}, \citenamefont {Maierh{\"o}fer},\ and\ \citenamefont {Usovitsch}}]{Klappert:2020nbg}%
  \BibitemOpen
  \bibfield  {author} {\bibinfo {author} {\bibfnamefont {J.}~\bibnamefont {Klappert}}, \bibinfo {author} {\bibfnamefont {F.}~\bibnamefont {Lange}}, \bibinfo {author} {\bibfnamefont {P.}~\bibnamefont {Maierh{\"o}fer}},\ and\ \bibinfo {author} {\bibfnamefont {J.}~\bibnamefont {Usovitsch}},\ }\bibfield  {title} {\bibinfo {title} {{Integral reduction with Kira 2.0 and finite field methods}},\ }\href {https://doi.org/10.1016/j.cpc.2021.108024} {\bibfield  {journal} {\bibinfo  {journal} {Comput. Phys. Commun.}\ }\textbf {\bibinfo {volume} {266}},\ \bibinfo {pages} {108024} (\bibinfo {year} {2021})},\ \Eprint {https://arxiv.org/abs/2008.06494} {arXiv:2008.06494 [hep-ph]} \BibitemShut {NoStop}%
\bibitem [{\citenamefont {Klappert}\ and\ \citenamefont {Lange}(2020)}]{Klappert:2019emp}%
  \BibitemOpen
  \bibfield  {author} {\bibinfo {author} {\bibfnamefont {J.}~\bibnamefont {Klappert}}\ and\ \bibinfo {author} {\bibfnamefont {F.}~\bibnamefont {Lange}},\ }\bibfield  {title} {\bibinfo {title} {{Reconstructing rational functions with FireFly}},\ }\href {https://doi.org/10.1016/j.cpc.2019.106951} {\bibfield  {journal} {\bibinfo  {journal} {Comput. Phys. Commun.}\ }\textbf {\bibinfo {volume} {247}},\ \bibinfo {pages} {106951} (\bibinfo {year} {2020})},\ \Eprint {https://arxiv.org/abs/1904.00009} {arXiv:1904.00009 [cs.SC]} \BibitemShut {NoStop}%
\bibitem [{\citenamefont {Goncharov}(1998)}]{Goncharov:1998kja}%
  \BibitemOpen
  \bibfield  {author} {\bibinfo {author} {\bibfnamefont {A.~B.}\ \bibnamefont {Goncharov}},\ }\bibfield  {title} {\bibinfo {title} {{Multiple polylogarithms, cyclotomy and modular complexes}},\ }\href {https://doi.org/10.4310/MRL.1998.v5.n4.a7} {\bibfield  {journal} {\bibinfo  {journal} {Math. Res. Lett.}\ }\textbf {\bibinfo {volume} {5}},\ \bibinfo {pages} {497} (\bibinfo {year} {1998})},\ \Eprint {https://arxiv.org/abs/1105.2076} {arXiv:1105.2076 [math.AG]} \BibitemShut {NoStop}%
\bibitem [{\citenamefont {Goncharov}(2001)}]{Goncharov:2001iea}%
  \BibitemOpen
  \bibfield  {author} {\bibinfo {author} {\bibfnamefont {A.~B.}\ \bibnamefont {Goncharov}},\ }\href@noop {} {\bibinfo {title} {{Multiple polylogarithms and mixed Tate motives}}} (\bibinfo {year} {2001}),\ \Eprint {https://arxiv.org/abs/math/0103059} {arXiv:math/0103059} \BibitemShut {NoStop}%
\bibitem [{\citenamefont {Garland}\ \emph {et~al.}(2002)\citenamefont {Garland}, \citenamefont {Gehrmann}, \citenamefont {Glover}, \citenamefont {Koukoutsakis},\ and\ \citenamefont {Remiddi}}]{Garland:2002ak}%
  \BibitemOpen
  \bibfield  {author} {\bibinfo {author} {\bibfnamefont {L.~W.}\ \bibnamefont {Garland}}, \bibinfo {author} {\bibfnamefont {T.}~\bibnamefont {Gehrmann}}, \bibinfo {author} {\bibfnamefont {E.~W.~N.}\ \bibnamefont {Glover}}, \bibinfo {author} {\bibfnamefont {A.}~\bibnamefont {Koukoutsakis}},\ and\ \bibinfo {author} {\bibfnamefont {E.}~\bibnamefont {Remiddi}},\ }\bibfield  {title} {\bibinfo {title} {{Two loop QCD helicity amplitudes for e+ e- ---{\ensuremath{>}} three jets}},\ }\href {https://doi.org/10.1016/S0550-3213(02)00627-2} {\bibfield  {journal} {\bibinfo  {journal} {Nucl. Phys. B}\ }\textbf {\bibinfo {volume} {642}},\ \bibinfo {pages} {227} (\bibinfo {year} {2002})},\ \Eprint {https://arxiv.org/abs/hep-ph/0206067} {arXiv:hep-ph/0206067} \BibitemShut {NoStop}%
\bibitem [{\citenamefont {Gehrmann}\ \emph {et~al.}(2023)\citenamefont {Gehrmann}, \citenamefont {Jakub{\v{c}}{\'\i}k}, \citenamefont {Mella}, \citenamefont {Syrrakos},\ and\ \citenamefont {Tancredi}}]{Gehrmann:2023zpz}%
  \BibitemOpen
  \bibfield  {author} {\bibinfo {author} {\bibfnamefont {T.}~\bibnamefont {Gehrmann}}, \bibinfo {author} {\bibfnamefont {P.}~\bibnamefont {Jakub{\v{c}}{\'\i}k}}, \bibinfo {author} {\bibfnamefont {C.~C.}\ \bibnamefont {Mella}}, \bibinfo {author} {\bibfnamefont {N.}~\bibnamefont {Syrrakos}},\ and\ \bibinfo {author} {\bibfnamefont {L.}~\bibnamefont {Tancredi}},\ }\bibfield  {title} {\bibinfo {title} {{Two-loop helicity amplitudes for V+jet production including axial vector couplings to higher orders in {\ensuremath{\epsilon}}}},\ }\href {https://doi.org/10.1007/JHEP09(2023)192} {\bibfield  {journal} {\bibinfo  {journal} {JHEP}\ }\textbf {\bibinfo {volume} {09}}\bibfield  {number} {\bibinfo  {number} { (2023)},\ \bibinfo {pages} {192}},\ }\Eprint {https://arxiv.org/abs/2306.10170} {arXiv:2306.10170 [hep-ph]} \BibitemShut {NoStop}%
\bibitem [{\citenamefont {Baikov}\ \emph {et~al.}(2009)\citenamefont {Baikov}, \citenamefont {Chetyrkin}, \citenamefont {Smirnov}, \citenamefont {Smirnov},\ and\ \citenamefont {Steinhauser}}]{Baikov:2009bg}%
  \BibitemOpen
  \bibfield  {author} {\bibinfo {author} {\bibfnamefont {P.~A.}\ \bibnamefont {Baikov}}, \bibinfo {author} {\bibfnamefont {K.~G.}\ \bibnamefont {Chetyrkin}}, \bibinfo {author} {\bibfnamefont {A.~V.}\ \bibnamefont {Smirnov}}, \bibinfo {author} {\bibfnamefont {V.~A.}\ \bibnamefont {Smirnov}},\ and\ \bibinfo {author} {\bibfnamefont {M.}~\bibnamefont {Steinhauser}},\ }\bibfield  {title} {\bibinfo {title} {{Quark and gluon form factors to three loops}},\ }\href {https://doi.org/10.1103/PhysRevLett.102.212002} {\bibfield  {journal} {\bibinfo  {journal} {Phys. Rev. Lett.}\ }\textbf {\bibinfo {volume} {102}},\ \bibinfo {pages} {212002} (\bibinfo {year} {2009})},\ \Eprint {https://arxiv.org/abs/0902.3519} {arXiv:0902.3519 [hep-ph]} \BibitemShut {NoStop}%
\bibitem [{\citenamefont {Gehrmann}\ \emph {et~al.}(2010)\citenamefont {Gehrmann}, \citenamefont {Glover}, \citenamefont {Huber}, \citenamefont {Ikizlerli},\ and\ \citenamefont {Studerus}}]{Gehrmann:2010tu}%
  \BibitemOpen
  \bibfield  {author} {\bibinfo {author} {\bibfnamefont {T.}~\bibnamefont {Gehrmann}}, \bibinfo {author} {\bibfnamefont {E.~W.~N.}\ \bibnamefont {Glover}}, \bibinfo {author} {\bibfnamefont {T.}~\bibnamefont {Huber}}, \bibinfo {author} {\bibfnamefont {N.}~\bibnamefont {Ikizlerli}},\ and\ \bibinfo {author} {\bibfnamefont {C.}~\bibnamefont {Studerus}},\ }\bibfield  {title} {\bibinfo {title} {{The quark and gluon form factors to three loops in QCD through to O$(\eps^2)$}},\ }\href {https://doi.org/10.1007/JHEP11(2010)102} {\bibfield  {journal} {\bibinfo  {journal} {JHEP}\ }\textbf {\bibinfo {volume} {11}}\bibfield  {number} {\bibinfo  {number} { (2010)},\ \bibinfo {pages} {102}},\ }\Eprint {https://arxiv.org/abs/1010.4478} {arXiv:1010.4478 [hep-ph]} \BibitemShut {NoStop}%
\bibitem [{\citenamefont {Gehrmann}\ and\ \citenamefont {Remiddi}(2000)}]{Gehrmann:1999as}%
  \BibitemOpen
  \bibfield  {author} {\bibinfo {author} {\bibfnamefont {T.}~\bibnamefont {Gehrmann}}\ and\ \bibinfo {author} {\bibfnamefont {E.}~\bibnamefont {Remiddi}},\ }\bibfield  {title} {\bibinfo {title} {{Differential equations for two-loop four-point functions}},\ }\href {https://doi.org/10.1016/S0550-3213(00)00223-6} {\bibfield  {journal} {\bibinfo  {journal} {Nucl. Phys. B}\ }\textbf {\bibinfo {volume} {580}},\ \bibinfo {pages} {485} (\bibinfo {year} {2000})},\ \Eprint {https://arxiv.org/abs/hep-ph/9912329} {arXiv:hep-ph/9912329} \BibitemShut {NoStop}%
\bibitem [{\citenamefont {Henn}(2013)}]{Henn:2013pwa}%
  \BibitemOpen
  \bibfield  {author} {\bibinfo {author} {\bibfnamefont {J.~M.}\ \bibnamefont {Henn}},\ }\bibfield  {title} {\bibinfo {title} {{Multiloop integrals in dimensional regularization made simple}},\ }\href {https://doi.org/10.1103/PhysRevLett.110.251601} {\bibfield  {journal} {\bibinfo  {journal} {Phys. Rev. Lett.}\ }\textbf {\bibinfo {volume} {110}},\ \bibinfo {pages} {251601} (\bibinfo {year} {2013})},\ \Eprint {https://arxiv.org/abs/1304.1806} {arXiv:1304.1806 [hep-th]} \BibitemShut {NoStop}%
\bibitem [{\citenamefont {Laporta}\ and\ \citenamefont {Remiddi}(2005)}]{Laporta:2004rb}%
  \BibitemOpen
  \bibfield  {author} {\bibinfo {author} {\bibfnamefont {S.}~\bibnamefont {Laporta}}\ and\ \bibinfo {author} {\bibfnamefont {E.}~\bibnamefont {Remiddi}},\ }\bibfield  {title} {\bibinfo {title} {{Analytic treatment of the two loop equal mass sunrise graph}},\ }\href@noop {} {\bibfield  {journal} {\bibinfo  {journal} {Nucl. Phys. B}\ }\textbf {\bibinfo {volume} {704}},\ \bibinfo {pages} {349} (\bibinfo {year} {2005})},\ \Eprint {https://arxiv.org/abs/hep-ph/0406160} {arXiv:hep-ph/0406160} \BibitemShut {NoStop}%
\bibitem [{\citenamefont {Argeri}\ and\ \citenamefont {Mastrolia}(2007)}]{Argeri:2007up}%
  \BibitemOpen
  \bibfield  {author} {\bibinfo {author} {\bibfnamefont {M.}~\bibnamefont {Argeri}}\ and\ \bibinfo {author} {\bibfnamefont {P.}~\bibnamefont {Mastrolia}},\ }\bibfield  {title} {\bibinfo {title} {{Feynman Diagrams and Differential Equations}},\ }\href@noop {} {\bibfield  {journal} {\bibinfo  {journal} {Int. J. Mod. Phys. A}\ }\textbf {\bibinfo {volume} {22}},\ \bibinfo {pages} {4375} (\bibinfo {year} {2007})},\ \Eprint {https://arxiv.org/abs/0707.4037} {arXiv:0707.4037 [hep-ph]} \BibitemShut {NoStop}%
\bibitem [{\citenamefont {Ahmed}\ and\ \citenamefont {Hasan}(2026{\natexlab{b}})}]{FrobInt:program}%
  \BibitemOpen
  \bibfield  {author} {\bibinfo {author} {\bibfnamefont {T.}~\bibnamefont {Ahmed}}\ and\ \bibinfo {author} {\bibfnamefont {S.~M.}\ \bibnamefont {Hasan}},\ }\href {https://github.com/smhrobi/FrobInt} {\bibinfo {title} {{FrobInt}}} (\bibinfo {year} {2026}{\natexlab{b}}),\ \bibinfo {note} {in-house program for the high-precision evaluation of Frobenius integrals, with manual, \url{https://github.com/smhrobi/FrobInt}}\BibitemShut {NoStop}%
\bibitem [{\citenamefont {Somogyi}(2011)}]{Somogyi:2011ir}%
  \BibitemOpen
  \bibfield  {author} {\bibinfo {author} {\bibfnamefont {G.}~\bibnamefont {Somogyi}},\ }\bibfield  {title} {\bibinfo {title} {{Angular integrals in d dimensions}},\ }\href {https://doi.org/10.1063/1.3615515} {\bibfield  {journal} {\bibinfo  {journal} {J. Math. Phys.}\ }\textbf {\bibinfo {volume} {52}},\ \bibinfo {pages} {083501} (\bibinfo {year} {2011})},\ \Eprint {https://arxiv.org/abs/1101.3557} {arXiv:1101.3557 [hep-ph]} \BibitemShut {NoStop}%
\bibitem [{\citenamefont {Ahmed}\ \emph {et~al.}(2025{\natexlab{a}})\citenamefont {Ahmed}, \citenamefont {Hasan},\ and\ \citenamefont {Rapakoulias}}]{Ahmed:2024pxr}%
  \BibitemOpen
  \bibfield  {author} {\bibinfo {author} {\bibfnamefont {T.}~\bibnamefont {Ahmed}}, \bibinfo {author} {\bibfnamefont {S.~M.}\ \bibnamefont {Hasan}},\ and\ \bibinfo {author} {\bibfnamefont {A.}~\bibnamefont {Rapakoulias}},\ }\bibfield  {title} {\bibinfo {title} {{Phase-space integrals through Mellin-Barnes representation}},\ }\href {https://doi.org/10.1103/xj2h-89q7} {\bibfield  {journal} {\bibinfo  {journal} {Phys. Rev. D}\ }\textbf {\bibinfo {volume} {112}},\ \bibinfo {pages} {L051903} (\bibinfo {year} {2025}{\natexlab{a}})},\ \Eprint {https://arxiv.org/abs/2410.18886} {arXiv:2410.18886 [hep-ph]} \BibitemShut {NoStop}%
\bibitem [{\citenamefont {Ahmed}\ \emph {et~al.}(2025{\natexlab{b}})\citenamefont {Ahmed}, \citenamefont {Hasan},\ and\ \citenamefont {Rapakoulias}}]{Ahmed:2025yrx}%
  \BibitemOpen
  \bibfield  {author} {\bibinfo {author} {\bibfnamefont {T.}~\bibnamefont {Ahmed}}, \bibinfo {author} {\bibfnamefont {S.~M.}\ \bibnamefont {Hasan}},\ and\ \bibinfo {author} {\bibfnamefont {A.}~\bibnamefont {Rapakoulias}},\ }\bibfield  {title} {\bibinfo {title} {{Angular phase-space integrals with four denominators through Mellin-Barnes}},\ }\href {https://doi.org/10.1007/JHEP11(2025)152} {\bibfield  {journal} {\bibinfo  {journal} {JHEP}\ }\textbf {\bibinfo {volume} {11}}\bibfield  {number} {\bibinfo  {number} { (2025)},\ \bibinfo {pages} {152}},\ }\Eprint {https://arxiv.org/abs/2508.15952} {arXiv:2508.15952 [hep-ph]} \BibitemShut {NoStop}%
\bibitem [{\citenamefont {Haug}\ \emph {et~al.}(2025)\citenamefont {Haug}, \citenamefont {Smirnov},\ and\ \citenamefont {Wunder}}]{Haug:2025sre}%
  \BibitemOpen
  \bibfield  {author} {\bibinfo {author} {\bibfnamefont {J.}~\bibnamefont {Haug}}, \bibinfo {author} {\bibfnamefont {V.~A.}\ \bibnamefont {Smirnov}},\ and\ \bibinfo {author} {\bibfnamefont {F.}~\bibnamefont {Wunder}},\ }\bibfield  {title} {\bibinfo {title} {{On multi-propagator angular integrals}},\ }\href {https://doi.org/10.1007/JHEP10(2025)001} {\bibfield  {journal} {\bibinfo  {journal} {JHEP}\ }\textbf {\bibinfo {volume} {10}},\ \bibinfo {pages} {001}},\ \Eprint {https://arxiv.org/abs/2508.00693} {arXiv:2508.00693 [hep-ph]} \BibitemShut {NoStop}%
\bibitem [{\citenamefont {Ahmed}\ \emph {et~al.}(2026{\natexlab{a}})\citenamefont {Ahmed}, \citenamefont {Banik}, \citenamefont {Hasan},\ and\ \citenamefont {Rapakoulias}}]{Ahmed:2026lam}%
  \BibitemOpen
  \bibfield  {author} {\bibinfo {author} {\bibfnamefont {T.}~\bibnamefont {Ahmed}}, \bibinfo {author} {\bibfnamefont {S.}~\bibnamefont {Banik}}, \bibinfo {author} {\bibfnamefont {S.~M.}\ \bibnamefont {Hasan}},\ and\ \bibinfo {author} {\bibfnamefont {A.}~\bibnamefont {Rapakoulias}},\ }\href@noop {} {\bibinfo {title} {{MBAnalytica: Analytic Evaluation of Mellin-Barnes Integrals}}} (\bibinfo {year} {2026}{\natexlab{a}}),\ \Eprint {https://arxiv.org/abs/2612.10555} {arXiv:2612.10555 [hep-ph]} \BibitemShut {NoStop}%
\bibitem [{\citenamefont {Ahmed}\ \emph {et~al.}(2026{\natexlab{b}})\citenamefont {Ahmed}, \citenamefont {Hasan},\ and\ \citenamefont {Rapakoulias}}]{Ahmed:2026sxb}%
  \BibitemOpen
  \bibfield  {author} {\bibinfo {author} {\bibfnamefont {T.}~\bibnamefont {Ahmed}}, \bibinfo {author} {\bibfnamefont {S.~M.}\ \bibnamefont {Hasan}},\ and\ \bibinfo {author} {\bibfnamefont {A.}~\bibnamefont {Rapakoulias}},\ }\href@noop {} {\bibinfo {title} {{Angular Phase-Space Integrals Are Multiple Polylogarithms}}} (\bibinfo {year} {2026}{\natexlab{b}}),\ \Eprint {https://arxiv.org/abs/2612.26088} {arXiv:2612.26088 [hep-ph]} \BibitemShut {NoStop}%
\bibitem [{\citenamefont {Ahmed}\ \emph {et~al.}(2025{\natexlab{c}})\citenamefont {Ahmed}, \citenamefont {Goyal}, \citenamefont {Hasan}, \citenamefont {Lee}, \citenamefont {Moch}, \citenamefont {Pathak}, \citenamefont {Rana}, \citenamefont {Rapakoulias},\ and\ \citenamefont {Ravindran}}]{Ahmed:2024owh}%
  \BibitemOpen
  \bibfield  {author} {\bibinfo {author} {\bibfnamefont {T.}~\bibnamefont {Ahmed}}, \bibinfo {author} {\bibfnamefont {S.}~\bibnamefont {Goyal}}, \bibinfo {author} {\bibfnamefont {S.~M.}\ \bibnamefont {Hasan}}, \bibinfo {author} {\bibfnamefont {R.~N.}\ \bibnamefont {Lee}}, \bibinfo {author} {\bibfnamefont {S.-O.}\ \bibnamefont {Moch}}, \bibinfo {author} {\bibfnamefont {V.}~\bibnamefont {Pathak}}, \bibinfo {author} {\bibfnamefont {N.}~\bibnamefont {Rana}}, \bibinfo {author} {\bibfnamefont {A.}~\bibnamefont {Rapakoulias}},\ and\ \bibinfo {author} {\bibfnamefont {V.}~\bibnamefont {Ravindran}},\ }\bibfield  {title} {\bibinfo {title} {{NNLO phase-space integrals for semi-inclusive deep-inelastic scattering}},\ }\href {https://doi.org/10.1103/22x4-dmmp} {\bibfield  {journal} {\bibinfo  {journal} {Phys. Rev. D}\ }\textbf {\bibinfo {volume} {112}},\ \bibinfo {pages} {014020} (\bibinfo {year} {2025}{\natexlab{c}})},\ \Eprint {https://arxiv.org/abs/2412.16509} {arXiv:2412.16509 [hep-ph]} \BibitemShut {NoStop}%
\bibitem [{\citenamefont {Anastasiou}\ \emph {et~al.}(2013)\citenamefont {Anastasiou}, \citenamefont {Duhr}, \citenamefont {Dulat},\ and\ \citenamefont {Mistlberger}}]{Anastasiou:2013srw}%
  \BibitemOpen
  \bibfield  {author} {\bibinfo {author} {\bibfnamefont {C.}~\bibnamefont {Anastasiou}}, \bibinfo {author} {\bibfnamefont {C.}~\bibnamefont {Duhr}}, \bibinfo {author} {\bibfnamefont {F.}~\bibnamefont {Dulat}},\ and\ \bibinfo {author} {\bibfnamefont {B.}~\bibnamefont {Mistlberger}},\ }\bibfield  {title} {\bibinfo {title} {{Soft triple-real radiation for Higgs production at N3LO}},\ }\href {https://doi.org/10.1007/JHEP07(2013)003} {\bibfield  {journal} {\bibinfo  {journal} {JHEP}\ }\textbf {\bibinfo {volume} {07}}\bibfield  {number} {\bibinfo  {number} { (2013)},\ \bibinfo {pages} {003}},\ }\Eprint {https://arxiv.org/abs/1302.4379} {arXiv:1302.4379 [hep-ph]} \BibitemShut {NoStop}%
\bibitem [{\citenamefont {Ahmed}\ \emph {et~al.}()\citenamefont {Ahmed}, \citenamefont {Hasan},\ and\ \citenamefont {Rapakoulias}}]{AhmedHasanRapakoulias:threshold}%
  \BibitemOpen
  \bibfield  {author} {\bibinfo {author} {\bibfnamefont {T.}~\bibnamefont {Ahmed}}, \bibinfo {author} {\bibfnamefont {S.~M.}\ \bibnamefont {Hasan}},\ and\ \bibinfo {author} {\bibfnamefont {A.}~\bibnamefont {Rapakoulias}},\ }\href@noop {} {\bibinfo {title} {{Semi-Inclusive Deep-Inelastic Scattering Beyond the Soft Limit at N$^3$LO QCD}}},\ \bibinfo {note} {to be submitted}\BibitemShut {NoStop}%
\bibitem [{\citenamefont {Ahmed}\ and\ \citenamefont {Hasan}()}]{AhmedHasan:masters}%
  \BibitemOpen
  \bibfield  {author} {\bibinfo {author} {\bibfnamefont {T.}~\bibnamefont {Ahmed}}\ and\ \bibinfo {author} {\bibfnamefont {S.~M.}\ \bibnamefont {Hasan}},\ }\href@noop {} {\bibinfo {title} {{Master integrals for semi-inclusive deep-inelastic scattering at third order in QCD}}},\ \bibinfo {note} {in preparation}\BibitemShut {NoStop}%
\bibitem [{\citenamefont {Moch}\ \emph {et~al.}(2004)\citenamefont {Moch}, \citenamefont {Vermaseren},\ and\ \citenamefont {Vogt}}]{Moch:2004pa}%
  \BibitemOpen
  \bibfield  {author} {\bibinfo {author} {\bibfnamefont {S.}~\bibnamefont {Moch}}, \bibinfo {author} {\bibfnamefont {J.~A.~M.}\ \bibnamefont {Vermaseren}},\ and\ \bibinfo {author} {\bibfnamefont {A.}~\bibnamefont {Vogt}},\ }\bibfield  {title} {\bibinfo {title} {{The Three loop splitting functions in QCD: The Nonsinglet case}},\ }\href {https://doi.org/10.1016/j.nuclphysb.2004.03.030} {\bibfield  {journal} {\bibinfo  {journal} {Nucl. Phys. B}\ }\textbf {\bibinfo {volume} {688}},\ \bibinfo {pages} {101} (\bibinfo {year} {2004})},\ \Eprint {https://arxiv.org/abs/hep-ph/0403192} {arXiv:hep-ph/0403192} \BibitemShut {NoStop}%
\bibitem [{\citenamefont {Vogt}\ \emph {et~al.}(2004)\citenamefont {Vogt}, \citenamefont {Moch},\ and\ \citenamefont {Vermaseren}}]{Vogt:2004mw}%
  \BibitemOpen
  \bibfield  {author} {\bibinfo {author} {\bibfnamefont {A.}~\bibnamefont {Vogt}}, \bibinfo {author} {\bibfnamefont {S.}~\bibnamefont {Moch}},\ and\ \bibinfo {author} {\bibfnamefont {J.~A.~M.}\ \bibnamefont {Vermaseren}},\ }\bibfield  {title} {\bibinfo {title} {{The Three-loop splitting functions in QCD: The Singlet case}},\ }\href {https://doi.org/10.1016/j.nuclphysb.2004.04.024} {\bibfield  {journal} {\bibinfo  {journal} {Nucl. Phys. B}\ }\textbf {\bibinfo {volume} {691}},\ \bibinfo {pages} {129} (\bibinfo {year} {2004})},\ \Eprint {https://arxiv.org/abs/hep-ph/0404111} {arXiv:hep-ph/0404111} \BibitemShut {NoStop}%
\bibitem [{\citenamefont {Mitov}\ \emph {et~al.}(2006)\citenamefont {Mitov}, \citenamefont {Moch},\ and\ \citenamefont {Vogt}}]{Mitov:2006ic}%
  \BibitemOpen
  \bibfield  {author} {\bibinfo {author} {\bibfnamefont {A.}~\bibnamefont {Mitov}}, \bibinfo {author} {\bibfnamefont {S.}~\bibnamefont {Moch}},\ and\ \bibinfo {author} {\bibfnamefont {A.}~\bibnamefont {Vogt}},\ }\bibfield  {title} {\bibinfo {title} {{Next-to-Next-to-Leading Order Evolution of Non-Singlet Fragmentation Functions}},\ }\href {https://doi.org/10.1016/j.physletb.2006.05.005} {\bibfield  {journal} {\bibinfo  {journal} {Phys. Lett. B}\ }\textbf {\bibinfo {volume} {638}},\ \bibinfo {pages} {61} (\bibinfo {year} {2006})},\ \Eprint {https://arxiv.org/abs/hep-ph/0604053} {arXiv:hep-ph/0604053} \BibitemShut {NoStop}%
\bibitem [{\citenamefont {Moch}\ and\ \citenamefont {Vogt}(2008)}]{Moch:2007tx}%
  \BibitemOpen
  \bibfield  {author} {\bibinfo {author} {\bibfnamefont {S.}~\bibnamefont {Moch}}\ and\ \bibinfo {author} {\bibfnamefont {A.}~\bibnamefont {Vogt}},\ }\bibfield  {title} {\bibinfo {title} {{On third-order timelike splitting functions and top-mediated Higgs decay into hadrons}},\ }\href {https://doi.org/10.1016/j.physletb.2007.10.069} {\bibfield  {journal} {\bibinfo  {journal} {Phys. Lett. B}\ }\textbf {\bibinfo {volume} {659}},\ \bibinfo {pages} {290} (\bibinfo {year} {2008})},\ \Eprint {https://arxiv.org/abs/0709.3899} {arXiv:0709.3899 [hep-ph]} \BibitemShut {NoStop}%
\bibitem [{\citenamefont {Almasy}\ \emph {et~al.}(2012)\citenamefont {Almasy}, \citenamefont {Moch},\ and\ \citenamefont {Vogt}}]{Almasy:2011eq}%
  \BibitemOpen
  \bibfield  {author} {\bibinfo {author} {\bibfnamefont {A.~A.}\ \bibnamefont {Almasy}}, \bibinfo {author} {\bibfnamefont {S.}~\bibnamefont {Moch}},\ and\ \bibinfo {author} {\bibfnamefont {A.}~\bibnamefont {Vogt}},\ }\bibfield  {title} {\bibinfo {title} {{On the Next-to-Next-to-Leading Order Evolution of Flavour-Singlet Fragmentation Functions}},\ }\href {https://doi.org/10.1016/j.nuclphysb.2011.08.028} {\bibfield  {journal} {\bibinfo  {journal} {Nucl. Phys. B}\ }\textbf {\bibinfo {volume} {854}},\ \bibinfo {pages} {133} (\bibinfo {year} {2012})},\ \Eprint {https://arxiv.org/abs/1107.2263} {arXiv:1107.2263 [hep-ph]} \BibitemShut {NoStop}%
\bibitem [{\citenamefont {Chen}\ \emph {et~al.}(2021)\citenamefont {Chen}, \citenamefont {Yang}, \citenamefont {Zhu},\ and\ \citenamefont {Zhu}}]{Chen:2020uvt}%
  \BibitemOpen
  \bibfield  {author} {\bibinfo {author} {\bibfnamefont {H.}~\bibnamefont {Chen}}, \bibinfo {author} {\bibfnamefont {T.-Z.}\ \bibnamefont {Yang}}, \bibinfo {author} {\bibfnamefont {H.~X.}\ \bibnamefont {Zhu}},\ and\ \bibinfo {author} {\bibfnamefont {Y.~J.}\ \bibnamefont {Zhu}},\ }\bibfield  {title} {\bibinfo {title} {{Analytic Continuation and Reciprocity Relation for Collinear Splitting in QCD}},\ }\href {https://doi.org/10.1088/1674-1137/abde2d} {\bibfield  {journal} {\bibinfo  {journal} {Chin. Phys. C}\ }\textbf {\bibinfo {volume} {45}},\ \bibinfo {pages} {043101} (\bibinfo {year} {2021})},\ \Eprint {https://arxiv.org/abs/2006.10534} {arXiv:2006.10534 [hep-ph]} \BibitemShut {NoStop}%
\bibitem [{\citenamefont {Liu}\ \emph {et~al.}(2018)\citenamefont {Liu}, \citenamefont {Ma},\ and\ \citenamefont {Wang}}]{Liu:2017jxz}%
  \BibitemOpen
  \bibfield  {author} {\bibinfo {author} {\bibfnamefont {X.}~\bibnamefont {Liu}}, \bibinfo {author} {\bibfnamefont {Y.-Q.}\ \bibnamefont {Ma}},\ and\ \bibinfo {author} {\bibfnamefont {C.-Y.}\ \bibnamefont {Wang}},\ }\bibfield  {title} {\bibinfo {title} {{A Systematic and Efficient Method to Compute Multi-loop Master Integrals}},\ }\href {https://doi.org/10.1016/j.physletb.2018.02.026} {\bibfield  {journal} {\bibinfo  {journal} {Phys. Lett. B}\ }\textbf {\bibinfo {volume} {779}},\ \bibinfo {pages} {353} (\bibinfo {year} {2018})},\ \Eprint {https://arxiv.org/abs/1711.09572} {arXiv:1711.09572 [hep-ph]} \BibitemShut {NoStop}%
\bibitem [{\citenamefont {Liu}\ and\ \citenamefont {Ma}(2023)}]{Liu:2022chg}%
  \BibitemOpen
  \bibfield  {author} {\bibinfo {author} {\bibfnamefont {X.}~\bibnamefont {Liu}}\ and\ \bibinfo {author} {\bibfnamefont {Y.-Q.}\ \bibnamefont {Ma}},\ }\bibfield  {title} {\bibinfo {title} {{AMFlow: A Mathematica package for Feynman integrals computation via auxiliary mass flow}},\ }\href {https://doi.org/10.1016/j.cpc.2022.108565} {\bibfield  {journal} {\bibinfo  {journal} {Comput. Phys. Commun.}\ }\textbf {\bibinfo {volume} {283}},\ \bibinfo {pages} {108565} (\bibinfo {year} {2023})},\ \Eprint {https://arxiv.org/abs/2201.11669} {arXiv:2201.11669 [hep-ph]} \BibitemShut {NoStop}%
\bibitem [{\citenamefont {Ebert}\ \emph {et~al.}(2020)\citenamefont {Ebert}, \citenamefont {Mistlberger},\ and\ \citenamefont {Vita}}]{Ebert:2020unb}%
  \BibitemOpen
  \bibfield  {author} {\bibinfo {author} {\bibfnamefont {M.~A.}\ \bibnamefont {Ebert}}, \bibinfo {author} {\bibfnamefont {B.}~\bibnamefont {Mistlberger}},\ and\ \bibinfo {author} {\bibfnamefont {G.}~\bibnamefont {Vita}},\ }\bibfield  {title} {\bibinfo {title} {{$N$-jettiness beam functions at N$^{3}$LO}},\ }\href {https://doi.org/10.1007/JHEP09(2020)143} {\bibfield  {journal} {\bibinfo  {journal} {JHEP}\ }\textbf {\bibinfo {volume} {09}}\bibfield  {number} {\bibinfo  {number} { (2020)},\ \bibinfo {pages} {143}},\ }\Eprint {https://arxiv.org/abs/2006.03056} {arXiv:2006.03056 [hep-ph]} \BibitemShut {NoStop}%
\bibitem [{\citenamefont {Baranowski}\ \emph {et~al.}(2023)\citenamefont {Baranowski}, \citenamefont {Behring}, \citenamefont {Melnikov}, \citenamefont {Tancredi},\ and\ \citenamefont {Wever}}]{Baranowski:2022vcn}%
  \BibitemOpen
  \bibfield  {author} {\bibinfo {author} {\bibfnamefont {D.}~\bibnamefont {Baranowski}}, \bibinfo {author} {\bibfnamefont {A.}~\bibnamefont {Behring}}, \bibinfo {author} {\bibfnamefont {K.}~\bibnamefont {Melnikov}}, \bibinfo {author} {\bibfnamefont {L.}~\bibnamefont {Tancredi}},\ and\ \bibinfo {author} {\bibfnamefont {C.}~\bibnamefont {Wever}},\ }\bibfield  {title} {\bibinfo {title} {{Beam functions for N-jettiness at N$^{3}$LO in perturbative QCD}},\ }\href {https://doi.org/10.1007/JHEP02(2023)073} {\bibfield  {journal} {\bibinfo  {journal} {JHEP}\ }\textbf {\bibinfo {volume} {02}}\bibfield  {number} {\bibinfo  {number} { (2023)},\ \bibinfo {pages} {073}},\ }\Eprint {https://arxiv.org/abs/2211.05722} {arXiv:2211.05722 [hep-ph]} \BibitemShut {NoStop}%
\bibitem [{\citenamefont {Moch}\ \emph {et~al.}(2005)\citenamefont {Moch}, \citenamefont {Vermaseren},\ and\ \citenamefont {Vogt}}]{Moch:2004xu}%
  \BibitemOpen
  \bibfield  {author} {\bibinfo {author} {\bibfnamefont {S.}~\bibnamefont {Moch}}, \bibinfo {author} {\bibfnamefont {J.~A.~M.}\ \bibnamefont {Vermaseren}},\ and\ \bibinfo {author} {\bibfnamefont {A.}~\bibnamefont {Vogt}},\ }\bibfield  {title} {\bibinfo {title} {{The Longitudinal structure function at the third order}},\ }\href {https://doi.org/10.1016/j.physletb.2004.11.063} {\bibfield  {journal} {\bibinfo  {journal} {Phys. Lett. B}\ }\textbf {\bibinfo {volume} {606}},\ \bibinfo {pages} {123} (\bibinfo {year} {2005})},\ \Eprint {https://arxiv.org/abs/hep-ph/0411112} {arXiv:hep-ph/0411112} \BibitemShut {NoStop}%
\bibitem [{\citenamefont {Vermaseren}\ \emph {et~al.}(2005)\citenamefont {Vermaseren}, \citenamefont {Vogt},\ and\ \citenamefont {Moch}}]{Vermaseren:2005qc}%
  \BibitemOpen
  \bibfield  {author} {\bibinfo {author} {\bibfnamefont {J.~A.~M.}\ \bibnamefont {Vermaseren}}, \bibinfo {author} {\bibfnamefont {A.}~\bibnamefont {Vogt}},\ and\ \bibinfo {author} {\bibfnamefont {S.}~\bibnamefont {Moch}},\ }\bibfield  {title} {\bibinfo {title} {{The Third-order QCD corrections to deep-inelastic scattering by photon exchange}},\ }\href {https://doi.org/10.1016/j.nuclphysb.2005.06.020} {\bibfield  {journal} {\bibinfo  {journal} {Nucl. Phys. B}\ }\textbf {\bibinfo {volume} {724}},\ \bibinfo {pages} {3} (\bibinfo {year} {2005})},\ \Eprint {https://arxiv.org/abs/hep-ph/0504242} {arXiv:hep-ph/0504242} \BibitemShut {NoStop}%
\bibitem [{\citenamefont {Hou}\ \emph {et~al.}(2021)\citenamefont {Hou} \emph {et~al.}}]{Hou:2019efy}%
  \BibitemOpen
  \bibfield  {author} {\bibinfo {author} {\bibfnamefont {T.-J.}\ \bibnamefont {Hou}} \emph {et~al.},\ }\bibfield  {title} {\bibinfo {title} {{New CTEQ global analysis of quantum chromodynamics with high-precision data from the LHC}},\ }\href {https://doi.org/10.1103/PhysRevD.103.014013} {\bibfield  {journal} {\bibinfo  {journal} {Phys. Rev. D}\ }\textbf {\bibinfo {volume} {103}},\ \bibinfo {pages} {014013} (\bibinfo {year} {2021})},\ \Eprint {https://arxiv.org/abs/1912.10053} {arXiv:1912.10053 [hep-ph]} \BibitemShut {NoStop}%
\bibitem [{\citenamefont {McGowan}\ \emph {et~al.}(2023)\citenamefont {McGowan}, \citenamefont {Cridge}, \citenamefont {Harland-Lang},\ and\ \citenamefont {Thorne}}]{McGowan:2022nag}%
  \BibitemOpen
  \bibfield  {author} {\bibinfo {author} {\bibfnamefont {J.}~\bibnamefont {McGowan}}, \bibinfo {author} {\bibfnamefont {T.}~\bibnamefont {Cridge}}, \bibinfo {author} {\bibfnamefont {L.~A.}\ \bibnamefont {Harland-Lang}},\ and\ \bibinfo {author} {\bibfnamefont {R.~S.}\ \bibnamefont {Thorne}},\ }\bibfield  {title} {\bibinfo {title} {{Approximate N$^{3}$LO parton distribution functions with theoretical uncertainties: MSHT20aN$^3$LO PDFs}},\ }\href {https://doi.org/10.1140/epjc/s10052-023-11236-0} {\bibfield  {journal} {\bibinfo  {journal} {Eur. Phys. J. C}\ }\textbf {\bibinfo {volume} {83}},\ \bibinfo {pages} {185} (\bibinfo {year} {2023})},\ \bibinfo {note} {[Erratum: Eur.Phys.J.C 83, 302 (2023)]},\ \Eprint {https://arxiv.org/abs/2207.04739} {arXiv:2207.04739 [hep-ph]} \BibitemShut {NoStop}%
\bibitem [{\citenamefont {Ball}\ \emph {et~al.}(2024)\citenamefont {Ball} \emph {et~al.}}]{NNPDF:2024nan}%
  \BibitemOpen
  \bibfield  {author} {\bibinfo {author} {\bibfnamefont {R.~D.}\ \bibnamefont {Ball}} \emph {et~al.} (\bibinfo {collaboration} {NNPDF}),\ }\bibfield  {title} {\bibinfo {title} {{The path to $\hbox {N}^3\hbox {LO}$ parton distributions}},\ }\href {https://doi.org/10.1140/epjc/s10052-024-12891-7} {\bibfield  {journal} {\bibinfo  {journal} {Eur. Phys. J. C}\ }\textbf {\bibinfo {volume} {84}},\ \bibinfo {pages} {659} (\bibinfo {year} {2024})},\ \Eprint {https://arxiv.org/abs/2402.18635} {arXiv:2402.18635 [hep-ph]} \BibitemShut {NoStop}%
\bibitem [{\citenamefont {Klemm}\ \emph {et~al.}(2024)\citenamefont {Klemm}, \citenamefont {Nega}, \citenamefont {Sauer},\ and\ \citenamefont {Plefka}}]{Klemm:2024bh}%
  \BibitemOpen
  \bibfield  {author} {\bibinfo {author} {\bibfnamefont {A.}~\bibnamefont {Klemm}}, \bibinfo {author} {\bibfnamefont {C.}~\bibnamefont {Nega}}, \bibinfo {author} {\bibfnamefont {B.}~\bibnamefont {Sauer}},\ and\ \bibinfo {author} {\bibfnamefont {J.}~\bibnamefont {Plefka}},\ }\bibfield  {title} {\bibinfo {title} {Calabi-yau periods for black hole scattering in classical general relativity},\ }\href {https://doi.org/10.1103/PhysRevD.109.124046} {\bibfield  {journal} {\bibinfo  {journal} {Phys. Rev. D}\ }\textbf {\bibinfo {volume} {109}},\ \bibinfo {pages} {124046} (\bibinfo {year} {2024})},\ \Eprint {https://arxiv.org/abs/2401.07899} {arXiv:2401.07899 [hep-th]} \BibitemShut {NoStop}%
\bibitem [{\citenamefont {Driesse}\ \emph {et~al.}(2025)\citenamefont {Driesse}, \citenamefont {Jakobsen}, \citenamefont {Klemm}, \citenamefont {Mogull}, \citenamefont {Nega}, \citenamefont {Plefka}, \citenamefont {Sauer},\ and\ \citenamefont {Usovitsch}}]{Driesse:2024cy}%
  \BibitemOpen
  \bibfield  {author} {\bibinfo {author} {\bibfnamefont {M.}~\bibnamefont {Driesse}}, \bibinfo {author} {\bibfnamefont {G.~U.}\ \bibnamefont {Jakobsen}}, \bibinfo {author} {\bibfnamefont {A.}~\bibnamefont {Klemm}}, \bibinfo {author} {\bibfnamefont {G.}~\bibnamefont {Mogull}}, \bibinfo {author} {\bibfnamefont {C.}~\bibnamefont {Nega}}, \bibinfo {author} {\bibfnamefont {J.}~\bibnamefont {Plefka}}, \bibinfo {author} {\bibfnamefont {B.}~\bibnamefont {Sauer}},\ and\ \bibinfo {author} {\bibfnamefont {J.}~\bibnamefont {Usovitsch}},\ }\bibfield  {title} {\bibinfo {title} {Emergence of calabi--yau manifolds in high-precision black-hole scattering},\ }\href {https://doi.org/10.1038/s41586-025-08984-2} {\bibfield  {journal} {\bibinfo  {journal} {Nature}\ }\textbf {\bibinfo {volume} {641}},\ \bibinfo {pages} {603} (\bibinfo {year} {2025})},\ \Eprint {https://arxiv.org/abs/2411.11846} {arXiv:2411.11846 [hep-th]} \BibitemShut {NoStop}%
\bibitem [{\citenamefont {Bern}\ \emph {et~al.}(2026)\citenamefont {Bern}, \citenamefont {Roiban}, \citenamefont {Ruf}, \citenamefont {Sergola}, \citenamefont {Smith}, \citenamefont {Wilhelm},\ and\ \citenamefont {Zeng}}]{Bern:2026full5PM}%
  \BibitemOpen
  \bibfield  {author} {\bibinfo {author} {\bibfnamefont {Z.}~\bibnamefont {Bern}}, \bibinfo {author} {\bibfnamefont {R.}~\bibnamefont {Roiban}}, \bibinfo {author} {\bibfnamefont {M.~S.}\ \bibnamefont {Ruf}}, \bibinfo {author} {\bibfnamefont {M.}~\bibnamefont {Sergola}}, \bibinfo {author} {\bibfnamefont {S.}~\bibnamefont {Smith}}, \bibinfo {author} {\bibfnamefont {M.}~\bibnamefont {Wilhelm}},\ and\ \bibinfo {author} {\bibfnamefont {M.}~\bibnamefont {Zeng}},\ }\href@noop {} {\bibinfo {title} {{Binary Black Hole Dynamics at Fifth Order in Newton's Constant}}} (\bibinfo {year} {2026}),\ \Eprint {https://arxiv.org/abs/2612.21281} {arXiv:2612.21281 [hep-th]} \BibitemShut {NoStop}%
\end{thebibliography}%
